\documentclass[]{aastex701}
\usepackage{multirow}

\newcommand{\dg}{^{\circ}}
\newcommand{\NTOT}{27}
\newcommand{\NGOOD}{12}

\submitjournal{PASP}

\begin{document}

\title{Spectroscopic redshifts of selected flat-spectrum radio sources II}

\author[0000-0003-0611-5784]{Dmitry Blinov}
\affiliation{Institute of Astrophysics, Foundation for Research and Technology – Hellas, N. Plastira 100, Voutes GR-70013, Heraklion, Greece}
\affiliation{University of Crete, Department of Physics \& Institute of Theoretical \& Computational Physics, 70013 Heraklion, Greece}
\email{blinov@ia.forth.gr}

\author[0000-0001-8382-3229]{Valentina Missaglia}
\affiliation{INAF – Osservatorio di Astrofisica e Scienza dello Spazio di Bologna, Via Gobetti 101, I-40129 Bologna, Italy}
\email{valentina.missaglia@inaf.it}

\author[0009-0004-1671-5454]{Alberto Floris}
\affiliation{University of Crete, Department of Physics \& Institute of Theoretical \& Computational Physics, 70013 Heraklion, Greece}
\affiliation{Institute of Astrophysics, Foundation for Research and Technology – Hellas, N. Plastira 100, Voutes GR-70013, Heraklion, Greece}
\affiliation{National Institute for Astrophysics (INAF), Astronomical Observatory of Padova, IT-35122 Padova, Italy}
\email{afloris@physics.uoc.gr}

\author[0000-0001-8952-676X]{Andreas Zezas}
\affiliation{Institute of Astrophysics, Foundation for Research and Technology – Hellas, N. Plastira 100, Voutes GR-70013, Heraklion, Greece}
\affiliation{University of Crete, Department of Physics \& Institute of Theoretical \& Computational Physics, 70013 Heraklion, Greece}
\email{azezas@ia.forth.gr}

\author[0000-0002-3777-6182]{Iv\'an Agudo}
\affiliation{Instituto de Astrof\'{\i}sica de Andaluc\'{\i}a-CSIC, Glorieta de la Astronom\'{\i}a s/n, 18008 Granada, Spain}
\email{iagudo@iaa.es}

\author[0000-0003-1117-2863]{Carolina Casadio}
\affiliation{Institute of Astrophysics, Foundation for Research and Technology – Hellas, N. Plastira 100, Voutes GR-70013, Heraklion, Greece}
\affiliation{University of Crete, Department of Physics \& Institute of Theoretical \& Computational Physics, 70013 Heraklion, Greece}
\email{ccasadio@ia.forth.gr}


\begin{abstract}

This paper presents the second campaign of spectroscopic observations conducted within the Search for Milli-Lenses (SMILE) program. SMILE aims to place statistical constraints on the occurrence of gravitationally lensed systems on milliarcsecond scales using high-resolution imaging with Very Long Baseline Interferometry (VLBI). The SMILE sample comprises a complete, flux-limited (8.4GHz) set of 4968 radio-loud active galactic nuclei drawn from the Cosmic Lens All-Sky Survey (CLASS).

As detailed in Paper~I, many sources in the sample lack accurate redshift measurements: they either have no redshift estimate in the available literature and catalogs or have only photometric estimates, many of which differ substantially among catalogs. Redshift measurements are required to convert angular scales to physical distances, derive intrinsic source luminosities, characterize jet kinematics, and draw cosmological and population-level inferences. This information gap therefore poses a direct obstacle to the scientific goals of SMILE. To address it, we initiated an observational program to obtain spectroscopic redshifts for the sample.

Here, we build on the initial observations reported in Paper~I and present the results of a second observing campaign conducted with the 2.2 m telescope at the Centro Astronómico Hispano-Alemán (CAHA, also known as the Calar Alto Observatory). Of the \NTOT{} sources targeted, we obtained spectroscopic redshifts for \NGOOD{} objects. Four of these redshifts are reported here for the first time.

\end{abstract}



\section{Introduction} \label{sec:Intro}

The Search for Milli-Lenses (SMILE) project\footnote{\url{https://smilescience.info/}} seeks to identify gravitational lens systems on milliarcsecond scales (millilenses) using high-resolution very long baseline interferometry (VLBI) observations of a large, complete sample of radio-loud active galactic nuclei (AGNs). Angular separations at the milliarcsecond level are sensitive to lensing by supermassive compact objects with masses of $10^6$--$10^9\,M_\odot$. This mass regime is particularly important for the standard $\Lambda$ cold dark matter ($\Lambda$CDM) paradigm, which predicts a much greater abundance of subgalactic dark matter halos ($\leq 10^{11}\,M_\odot$) than has been confirmed observationally \citep{Bullock2017}.

The SMILE sample consists of 4968 flat-spectrum radio sources \citep{Loudas2022} drawn from the Cosmic Lens All-Sky Survey \citep[CLASS;][]{Myers2003,Browne2003}. We applied an 8 GHz flux-density threshold of $\geq 50$ mJy to the full CLASS catalog, yielding a complete flat-spectrum sample spanning declinations from $0\dg$ to $+75\dg$.

Accurate redshifts are fundamental to several aspects of the SMILE analysis. The lensing cross sections required for statistical studies depend on the source and lens distances \citep{Loudas2022}, while the interpretation of the compact radio structure in terms of physical scales also requires redshifts. This is particularly important for distinguishing genuine millilensing candidates from compact symmetric objects (CSOs), a significant class of contaminants in millilens searches \citep{Potzl2025}. CSOs are characterized by projected linear sizes $\lesssim 1$ kpc \citep{Kiehlmann2024}. Reliable redshifts are therefore needed to convert the observed angular separations of compact radio components into linear scales and thereby assess whether their morphology is consistent with a CSO. Redshifts are also required to infer intrinsic component luminosities and to construct physical models of confirmed millilens systems. Securing spectroscopic redshifts for as much of the sample as possible is therefore a central objective of SMILE.

To this end, we compiled redshifts from major surveys and catalogs. We cross-matched the SMILE sample with several optical and spectroscopic catalogs. These include the Optical Characteristics of Astrometric Radio Sources catalog \citep[OCARS;][]{Malkin2016}, the Sloan Digital Sky Survey Data Release 18 \citep[SDSS DR18;][]{Almeida2023}, the Sloan Digital Sky Survey DR20 quasar spectral-property catalog \citep{Aghakhanloo2026}, and the Million Quasars Catalogue \citep[Milliquas v8;][]{Flesch2023}. We also used photometric catalogs, including the Pan-STARRS1 Source Types and Redshifts with Machine Learning catalog \citep[PS1-STRM;][]{Beck2021}, the Dark Energy Spectroscopic Instrument (DESI) Legacy Imaging Surveys DR8 and DR10 \citep{Dey2019}, and the Javalambre Photometric Local Universe Survey \citep[J-PLUS;][]{Hernan2026}. Additional spectroscopic redshift information was obtained from DESI Spectroscopic Data Release 1 \citep[DESI DR1;][]{Karim2025} and the Large Sky Area Multi-Object Fiber Spectroscopic Telescope (LAMOST) Quasar Survey DR1--DR12 \citep{Ai2016,Dong2018,Yao2019,Jin2023,Lyu2026}. We also checked the Catalog of 5 Million Quasars from the Zwicky Transient Facility \citep[QZO;][]{Nakoneczny2025}, the CatGlobe catalog \citep{Fu2025}, and the catalog of photometric redshifts derived from the Dark Energy Survey (DES) Y6 Gold catalog data supplemented with Wide-field Infrared Survey Explorer (WISE) photometry \citep{Puebla2026}. Finally, we included SIMBAD \citep{Wenger2000A} and the NASA/IPAC Extragalactic Database \citep[NED;][]{Helou1991}. Despite this extensive cross-matching, 946 sources have only photometric redshifts, while 481 have no redshift information. The remaining 3541 sources therefore have secure spectroscopic redshifts. Although large-scale data-processing and machine-learning efforts \citep[e.g., Gaia;][]{BailerJones2023} can provide redshifts for millions of extragalactic sources, careful visual inspection of individual spectra can identify failures in automated pipelines, including those that process spectroscopic data. The catalogs listed above frequently report conflicting redshifts for the same source. Two illustrative examples are discussed below. Section~\ref{subsec:J1904} describes a source for which the redshift derived from Gaia's low-resolution spectroscopic data is completely inconsistent with two other independent spectroscopic measurements, including our own, while Section~\ref{subsec:J2040} presents a case in which a photometric redshift from the literature differs from our spectroscopic measurement by more than $5\sigma$.

To address this shortfall, we established a dedicated spectroscopic follow-up campaign using several optical facilities. Initial results  from the 1.3 m telescope at Skinakas Observatory were reported by \citet[][hereafter Paper~I]{Blinov2026}, in which we determined redshifts for six sources. Here, we present the second installment of this effort: new spectroscopic redshifts for \NGOOD{} AGNs observed with the 2.2 m telescope at CAHA.

\section{Observations and data reduction} \label{sec:Obs}

From the SMILE sample, we selected sources without spectroscopic redshift measurements whose reported $r$, $R$, $V$, or $RPmag$ magnitudes were between 17.6 and 19.6 mag, based on the Pan-STARRS (PS1) DR1 catalog \citep{Chambers2016}, Gaia DR3 \citep{GaiaDR3}, or OCARS catalogs. During the analysis, however, we found that several targets had magnitudes outside this range, either because of source confusion with a brighter nearby object or because of intrinsic variability (see Sec.~\ref{sec:res} for details). The observing program was divided into two semesters according to source visibility and the available observing time.

Observations were obtained in 2023 and 2024 (proposal IDs 23B-2.2-012 and 24A-2.2-005; PI I. Agudo) with the 2.2 m telescope at Calar Alto in Spain, using the Calar Alto Faint Object Spectrograph (CAFOS). We used the G-100 grism, which covers approximately 4300--8300 \AA\ at a dispersion of approximately 2 \AA\ pixel$^{-1}$. The typical spectral resolving power of our observations was $R=890$--1100, depending on the slit width and observing conditions.

We reduced the data using the dedicated Python pipeline described in Paper~I. All science frames were bias-subtracted and flat-field corrected. Wavelength calibration was performed using HgCdAr comparison-lamp exposures obtained immediately before or after each target observation to account for possible changes in the instrumental setup. During data reduction, we identified an unexpected issue affecting the wavelength calibration. Some comparison-lamp exposures were obtained immediately after the calibration lamp was switched on, before it reached a stable operating state. Consequently, these spectra differed substantially from the reference lamp spectra in the CAFOS calibration documentation\footnote{\url{https://w3.caha.es/CAHA/Instruments/CAFOS/comp.html}} and instrument manual: several expected emission lines were absent, and the line-intensity ratios differed. Nevertheless, we found empirically that the wavelengths of the remaining emission lines were unaffected. Because CAFOS is highly stable, with line positions varying by only a few pixels among observing epochs, the remaining lines provided sufficient reference points to derive reliable wavelength solutions across the full spectral range. The root-mean-square (rms) residuals of the wavelength solutions were propagated in quadrature into the uncertainties of the measured emission-line positions. One-dimensional spectra were extracted using apertures that enclosed more than 90\% of the source flux. The sky background was estimated from two source-free regions adjacent to the target spectrum and was subtracted during extraction.

Absolute flux calibration was not applied, as our analysis is based solely on the identification and centroid measurements of spectral features rather than on their fluxes. The local continuum of each extracted spectrum was fitted with a fourth-order polynomial and subtracted. The fit was performed iteratively, with emission and absorption features excluded through sigma clipping.

Emission-line profiles were modeled with Gaussian functions to determine their central wavelengths. When multiple spectral features were blended, up to three Gaussian components were fitted simultaneously. The source redshift was computed as the weighted mean of the redshifts derived from the individual identified lines, with the uncertainty estimated as the standard error of the mean of the contributing measurements. For sources with redshift uncertainties below $10^{-4}$, the measured redshifts were corrected to the Solar System barycentric frame.

\section{Results} \label{sec:res}

Here we summarize the spectroscopic results for all \NTOT{} sources and present spectra with line identifications for \NGOOD{} sources, four of which have been spectroscopically measured for the first time.

\subsection{J000653+413513}

\begin{figure}[ht!]
\plotone{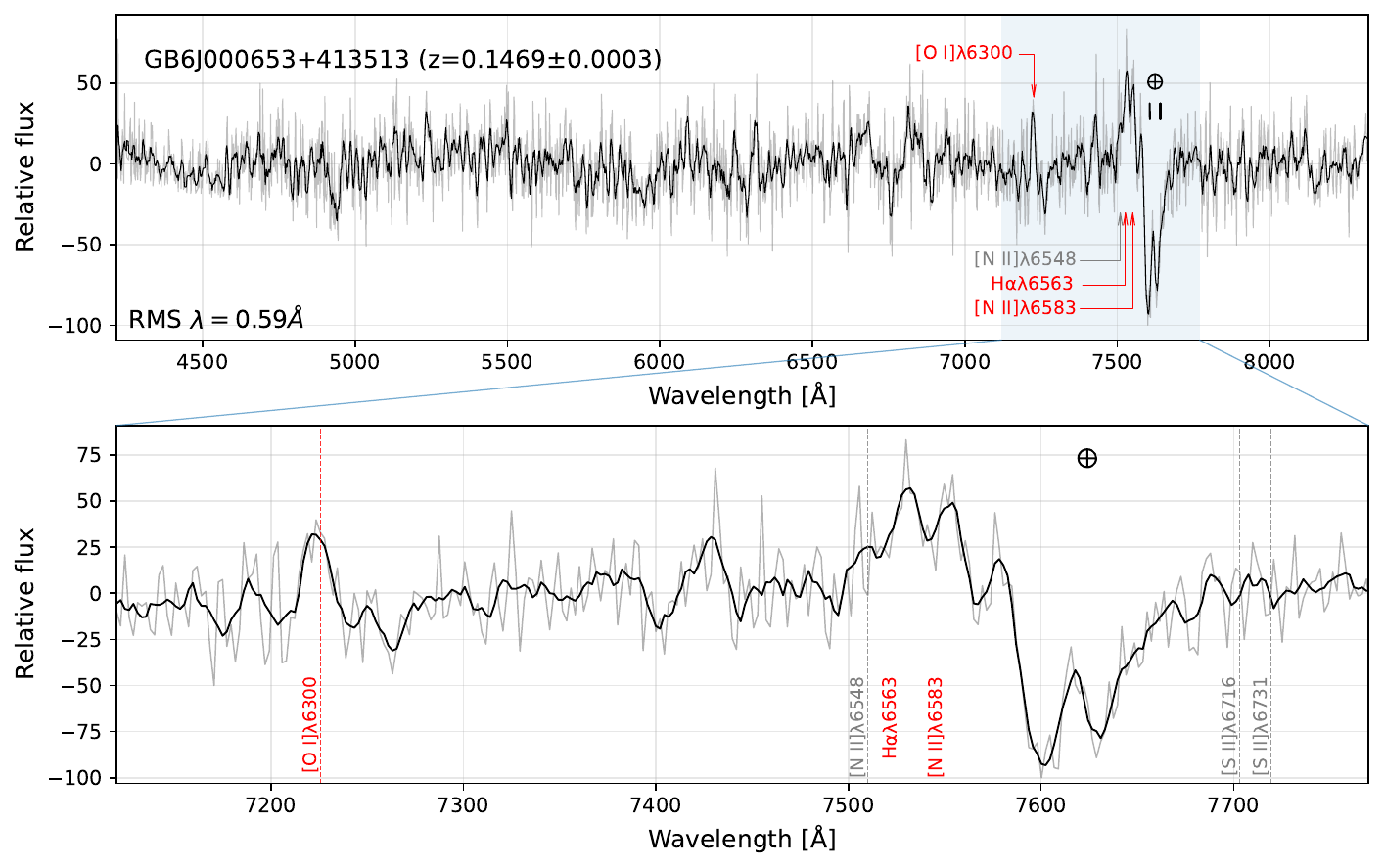}
\caption{Spectrum of GB6 J000653+413513 with identified lines. The original spectrum is shown in gray, and the smoothed spectrum is shown in black. Here and throughout, the rms residual of the wavelength solution is indicated in the plots as RMS $\lambda$.
\label{fig:J0006}}
\end{figure}

GB6 J000653+413513 (R.A. = 00:06:53.31, decl. = 41:35:11.5) is offset by 86 mas from an optical source with $r=19.08$~mag (see Fig.~\ref{fig:grid1}) in the Pan-STARRS1 Data Release 2 \citep[hereafter PS1 DR2;][]{Magnier2020}. The photometric redshift estimates are $z=0.159\pm0.045$ in PS1-STRM and $z=0.3$ in OCARS, with the latter attributed to Milliquas. However, the source is absent from the latest Milliquas v8 \citep{Flesch2023}. Our spectrum, obtained with a 5400 sec exposure, is shown in Figure~\ref{fig:J0006}. For visualization only, we also show a version smoothed with a Savitzky--Golay filter \citep{Savitzky1964}.
We identified [O~I] $\lambda6300$, H$_\alpha$, and [N~II] $\lambda6583$ lines. From these lines, we derived a redshift of $z=0.1469\pm0.0003$, consistent with the PS1-STRM photometric estimate.

\subsection{J002322+253919}

GB6 J002322+253919 (R.A. = 00:23:23.01, decl. = 25:39:18.0) is offset by 140 mas from an optical source with $r=23.29$~mag (see Fig.~\ref{fig:grid1}) in DESI LS DR10, which also gives a photometric redshift of $z=1.32\pm0.46$. The source has no counterpart in the Pan-STARRS or Gaia catalogs, although it is visible in the PS1 DR1 stacked color image as a faint source at the eastern edge of a galaxy with $r=20.25$ mag (PS1 DR2), at a projected distance of 2.1 arcsec from the galaxy center.

During the observations, the slit was centered on the galaxy, and the optical counterpart of the radio source fell just outside it. Although the galaxy is approximately three magnitudes brighter than the putative counterpart, its spectrum had a mean signal-to-noise ratio (S/N) of only $\sim 2$ in the 3900 sec exposure. Consequently, we could not identify any spectral features or measure its redshift.

\subsection{J014738+485940}

GB6 J014738+485940 (R.A. = 01:47:37.78, decl. = 48:59:37.5) is offset by 17 mas from an optical source with $G=19.04$~mag in Gaia DR3 (see Fig.~\ref{fig:grid1}). It lies between two brighter sources with significant proper motions that are therefore likely Galactic stars. OCARS lists a photometric redshift of $z=1.5$, attributed to Milliquas. However, the source is absent from Milliquas v8. The lack of photometric measurements in most catalogs is probably due to confusion with the nearby stars.

Stellar contamination also affects our 1800 sec spectrum of the target. We tentatively detect a single emission feature at $\lambda\approx7458$ \AA; however, without additional identifiable features, we cannot determine a reliable redshift.

\subsection{J033818+224346}

\begin{figure}[ht!]
\plotone{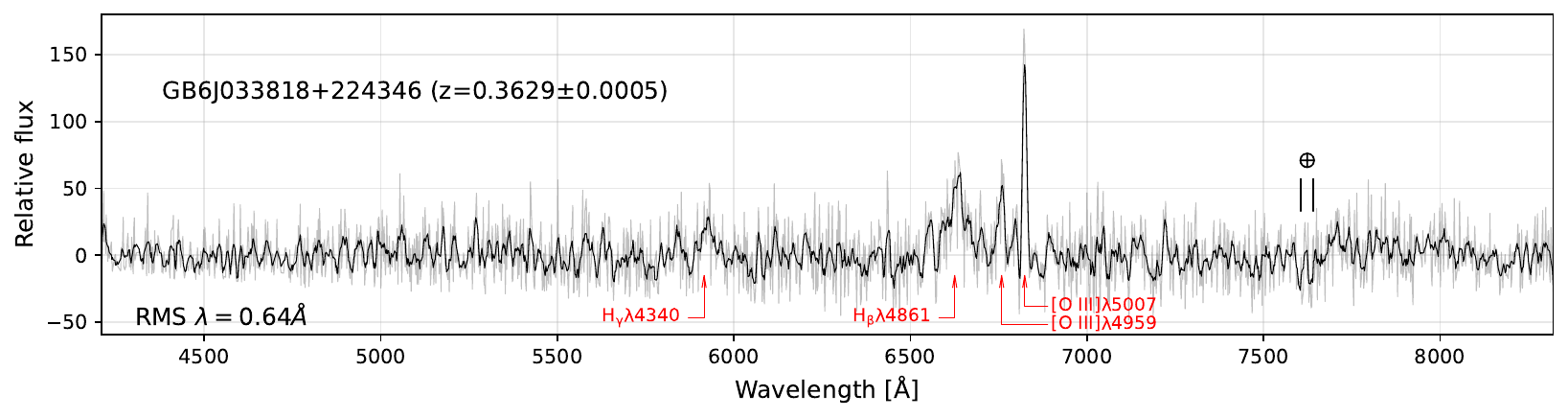}
\caption{Spectrum of GB6 J033818+224346 with identified lines. The original spectrum is shown in gray, while the black line shows the smoothed version.
\label{fig:J0338}}
\end{figure}

GB6 J033818+224346 (R.A. = 03:38:17.82, decl. = 22:43:36.0) is offset by 74 mas from an optical source with $r=18.86$~mag in PS1 DR2 (see Fig.~\ref{fig:grid1}). The photometric redshift estimates are $z=0.403688$ from QZO and $z=0.4094$ from CatGlobe. OCARS reports $z_{\rm spec}=0.3645$ from Quaia \citep{StoreyFisher2024}, which is listed as $z_{\rm spec}=0.37\pm0.06$ when rounded to the appropriate number of significant digits. Our spectrum, obtained with a 2600 sec exposure, is shown in Figure~\ref{fig:J0338}. The median S/N per pixel is approximately 3 and reaches 10 in the strongest line.
Despite the low S/N, we identified H$_\gamma$, H$_\beta$, and the [O~III] $\lambda\lambda 4959, 5007$ doublet. Using these lines, we measured $z=0.3629\pm0.0005$, consistent with the value reported by Quaia within the uncertainty.

\subsection{J063352+393955}

\begin{figure}[ht!]
\plotone{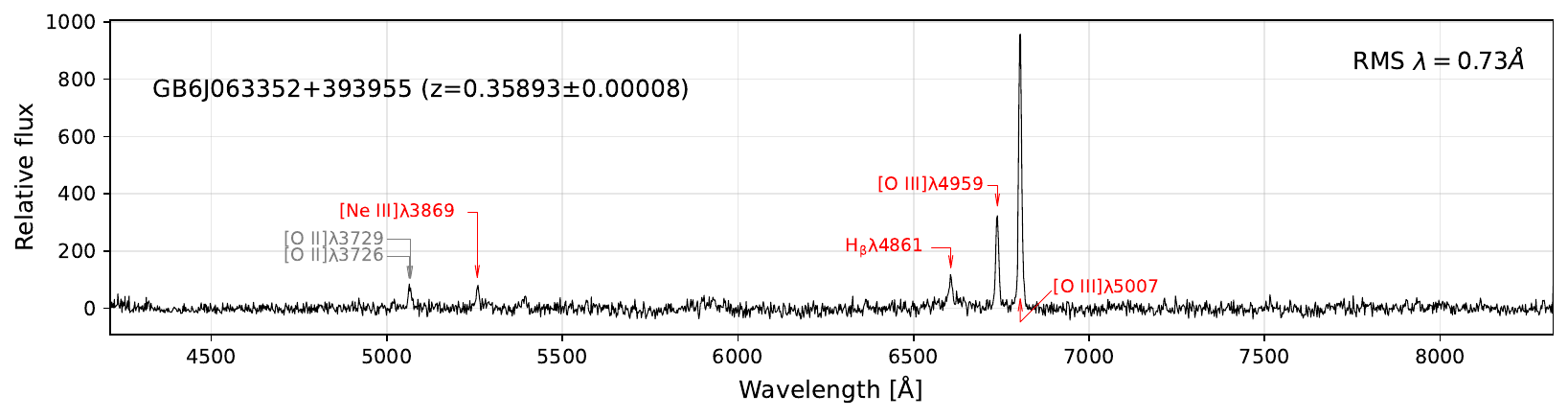}
\caption{Spectrum of GB6 J063352+393955 with identified lines. The lines indicated in red were used for the redshift determination.
\label{fig:J0633}}
\end{figure}

GB6 J063352+393955 (R.A. = 06:33:52.12, decl. = 39:39:50.7) is offset by 74 mas from an optical source of $r=17.80$~mag in PS1 DR2 (see Fig.~\ref{fig:grid1}). QZO and CatGlobe report photometric redshifts of 0.327631 and 0.354109, respectively. OCARS reports the value from Quaia, where it is $z_{\rm spec}=0.4\pm0.1$. Our spectrum, obtained with a 1000 sec exposure, is shown in Figure~\ref{fig:J0633}. The median S/N per pixel is approximately 4 and reaches 30 in the strongest line.
We identified [Ne~III] $\lambda3869$, H$_\beta$, and [O~III] $\lambda\lambda 4959, 5007$. Using these lines, we measured $z_{\rm spec}=0.35890\pm0.00008$. A prominent feature is also consistent with the expected position of the [O~II] $\lambda\lambda 3726, 3729$ doublet, but we did not use it in the redshift determination. Our redhift is consistent with the only external $z_{\rm spec}$ estimate from Quaia within uncertainties.

\subsection{J063651+693032}

GB6 J063651+693032 (R.A. = 06:36:52.24, decl. = 69:30:33.7) is offset by 30 mas from an optical source with $r=19.40$~mag in PS1 DR2 (see Fig.~\ref{fig:grid1}). CatGlobe reports a photometric redshift of $z=0.363417$. OCARS lists the value from Quaia $z_{\rm spec}=0.57\pm0.17$, whereas DESI DR1 reports $z_{\rm spec}=0.40632\pm0.00006$ for the same source. These spectroscopic measurements were not available at the time of our observations.

Our 4400 sec exposure yielded a spectrum with a very low mean S/N of $\sim 2$, too low to identify any emission features. Given the substantial discrepancy between the Quaia and DESI DR1 redshifts, we inspected the DESI spectrum visually. H$_\alpha$, [N~II], and several oxygen emission lines are clearly detected, confirming $z_{\rm spec}=0.40632\pm0.00006$.

\subsection{J070433+263815}

GB6 J070433+263815 (R.A. = 07:04:33.26, decl. = 26:38:12.1) is offset by 21 mas from an optical source with $G=19.0$~mag in Gaia DR3 (see Fig.~\ref{fig:grid1}), located 1.3 arcsec from a brighter source with $G=16.2$ mag. The brighter source is probably a star, as indicated by its highly significant parallax and proper motion. No redshift estimates are available for the target. In our 2400 sec exposure, the target spectrum is heavily contaminated by light from the nearby star. We attempted to subtract the contamination by placing the sky-subtraction aperture so that it partially intersected the stellar spectrum, but no prominent emission features were detected.

\subsection{J172421+164826}

GB6 J172421+164826 (R.A. = 17:24:21.40, decl. = 16:48:19.0) is offset by 28 mas from an optical source with $r=22.42$ mag in DESI DR1 (see Fig.~\ref{fig:grid1}). PS1-STRM and DESI LS DR10 report photometric redshifts of $1.04\pm0.66$ and $1.07\pm0.21$, respectively, and DESI DR1 reports a spectroscopic redshift of $z_{\rm spec}=1.0356\pm0.0003$. Our 4000 sec exposure yielded a spectrum with a low mean S/N of $\sim 3$, too low to identify any emission features.

\subsection{J173142+172517}

GB6 J173142+172517 (R.A. = 17:31:43.18, decl. = +17:25:28.9) is offset by 567 mas from an optical source with $r = 18.15$~mag in PS1 DR2, whereas the closest source in DESI LS DR10, with $r = 23.73$~mag, is offset by 107 mas from the radio position (see Fig.~\ref{fig:grid1}). It is unclear whether the sources in the two optical catalogs are the same object or two separate sources. In the former case, such a large brightness change would be consistent only with blazar variability. The photometric redshift estimates, $0.77\pm0.17$ from PS1-STRM and $1.14\pm0.52$ from DESI LS DR10, differ but are consistent within their uncertainties. The source was in a faint state during our observations: it was not visible in the acquisition image, and no spectrum was detected in our 1200 sec exposure.

\subsection{J174752+144759}

GB6 J174752+144759 (R.A. = 17:47:52.40, decl. = 14:48:36.3) is offset by 155 mas from an optical source with $G=19.29$ mag in Gaia DR3 (see Fig.~\ref{fig:grid1}). The source is 12 arcsec from a bright $V=8.3$ mag star. No redshift estimates are available. In our 1200 sec exposure, the target spectrum is barely visible within the bright halo of the nearby star, and no emission features are detected.

\subsection{J175818+143008}

GB6 J175818+143008 (R.A. = 17:58:19.19, decl. = 14:29:56.8) is offset by 23 mas from an optical source with $r=19.19$ mag in PS1 DR2 (see Fig.~\ref{fig:grid1}). PS1-STRM and OCARS report photometric redshifts of $z=0.152\pm0.007$ and $z=0.3$, respectively; the latter is attributed to Milliquas. However, the source is absent from Milliquas v8. Our 2400 sec exposure yielded a spectrum with a mean S/N below 2, partly because of the elevated background from a nearby bright star. We therefore could not identify any emission lines.

\subsection{J180837+061203}

\begin{figure}[ht!]
\plotone{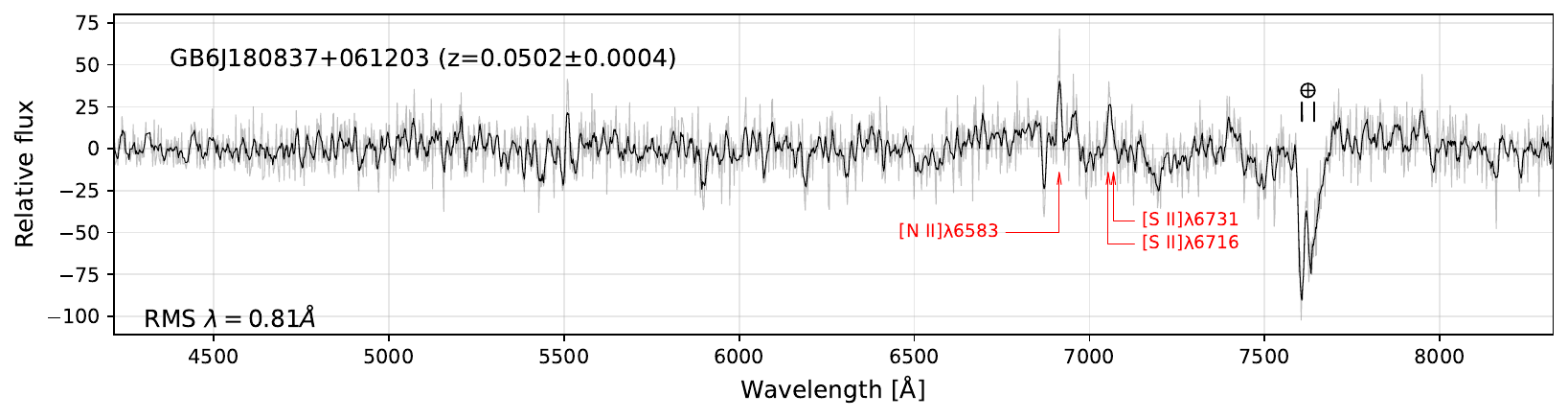}
\caption{Spectrum of GB6 J180837+061203 with identified lines. The original spectrum is shown in gray, and the smoothed spectrum is shown in black.
\label{fig:J1808}}
\end{figure}

GB6 J180837+061203 (R.A. = 18:08:37.04, decl. = 06:12:02.3) is offset by 25 mas from an optical source of $r=17.09$ mag in PS1 DR2, visually classified as an elliptical galaxy (see Fig.~\ref{fig:grid1}). PS1-STRM and the 2MASS Redshift Survey \citep{Huchra2012} report redshifts of $z=0.037\pm0.002$ and $z=0.0501$, respectively. Our spectrum, obtained with a 600 sec exposure, is shown in Figure~\ref{fig:J1808}. The median S/N per pixel is approximately 7 and reaches a maximum of 13.
The spectrum exhibits only two weak emission features, which remain visible when we vary the extraction aperture to minimize host-galaxy contamination of the nuclear spectrum. We tentatively identify these features as [N~II] $\lambda6583$ and the blended [S~II] $\lambda\lambda 6716, 6731$ doublet, while $H_{\alpha}$ is not detected. Because the host galaxy is prominent and appears to be elliptical, strong Balmer absorption could mask underlying $H_{\alpha}$ emission. If our identification is correct, fitting the lines yields $z_{\rm spec}=0.0502\pm0.0004$, in excellent agreement with the 2MASS Redshift Survey value. Deeper spectroscopic observations are required to confirm the line identification.

\subsection{J181549+341714}

\begin{figure}[ht!]
\plotone{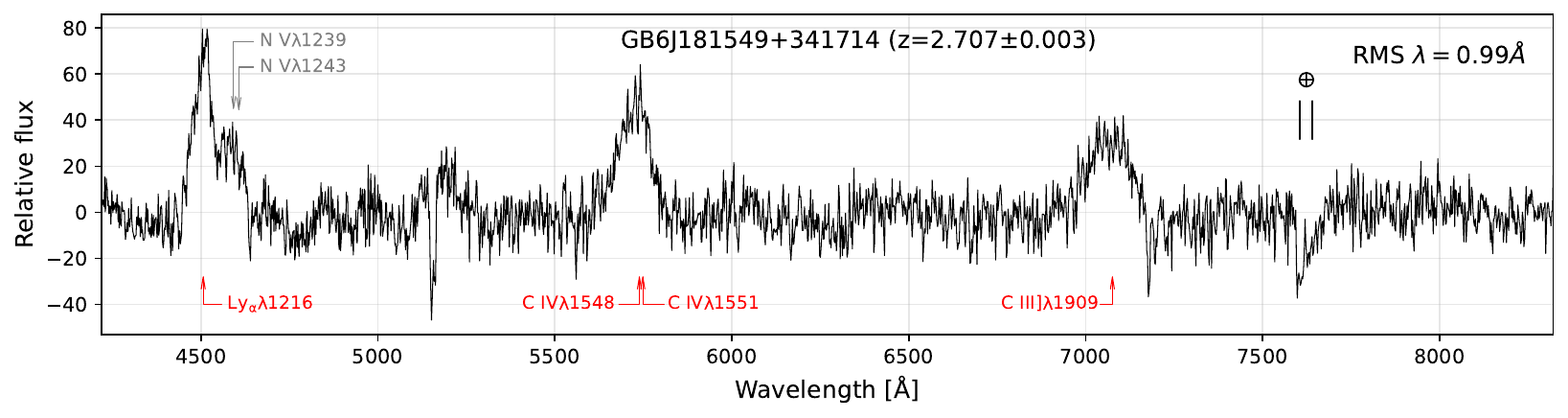}
\caption{Spectrum of GB6 J181549+341714 with identified lines. Only the lines marked in red were used for the redshift determination.
\label{fig:J1815}}
\end{figure}

GB6 J181549+341714 (R.A. = 18:15:50.06, decl. = 34:17:42.2) is offset by 32 mas from an optical source with $r=19.46$~mag in PS1 DR2 (see Fig.~\ref{fig:grid1}). Reported redshifts include the photometric values $z=1.96253$ from QZO and $z=2.28603$ from CatGlobe and the spectroscopic values $z=2.7047\pm0.0001$ from DESI DR1 and $z=2.7129$ from LAMOST\@. Our spectrum, obtained with a total exposure time of 8800 sec over two nights, is shown in Figure~\ref{fig:J1815}. We identify several prominent emission features.
Using Ly$_\alpha$, C~IV $\lambda\lambda 1548, 1551$, and C~III] $\lambda1909$, we measured $z_{\rm spec}=2.707\pm0.003$. A possible blended N~V $\lambda\lambda 1239, 1243$ doublet is also visible, but we did not use it to determine the redshift. Our $z_{\rm spec}$ value agrees with the DESI DR1 redshift within $1\sigma$ and differs from the LAMOST value by $<2\sigma$ ($\approx500$ km s$^{-1}$). This level of difference is expected for redshifts based on broad high-ionization lines such as C~IV, which are often blueshifted by several hundred km s$^{-1}$ relative to the systemic redshift.

\subsection{J182933+373606}

\begin{figure}[ht!]
\plotone{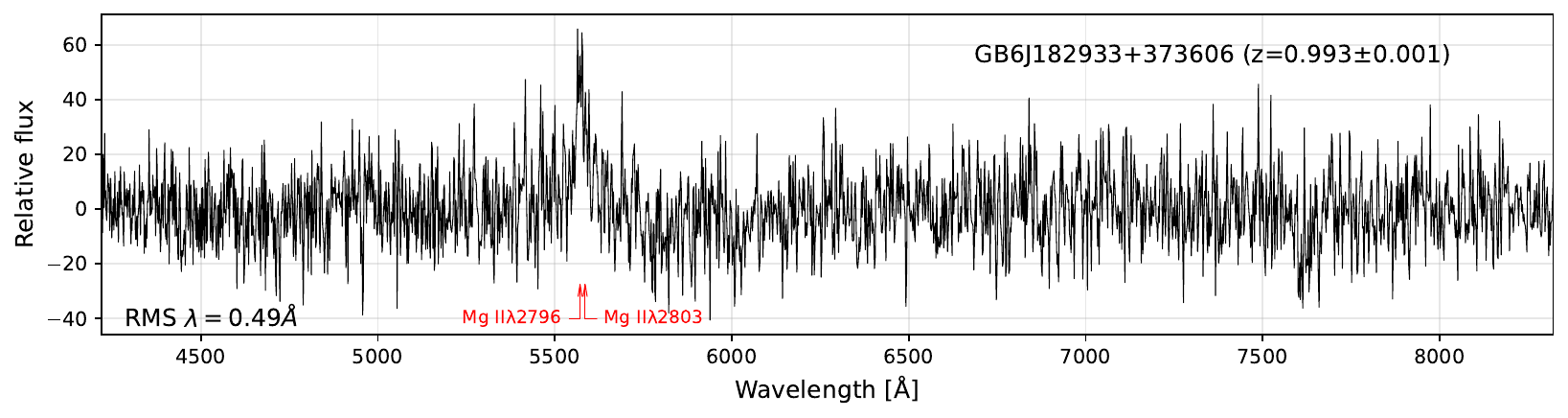}
\caption{Spectrum of GB6 J182933+373606. Assuming that the redshift reported by Quaia is approximately correct, we identify the feature at 5574 \AA\  as the blended Mg~II $\lambda\lambda 2795, 2802$ doublet.
\label{fig:J1829}}
\end{figure}

GB6 J182933+373606 (R.A. = 18:29:33.50, decl. = 37:36:07.5) is offset by 37 mas from an optical source with $r=18.39$~mag in PS1 DR2 (see Fig.~\ref{fig:grid1}). OCARS reports the value from Quaia $z_{\rm spec}=1.0\pm0.08$, whereas CatGlobe reports a photometric redshift of $z=0.976018$. Figure~\ref{fig:J1829} shows our spectrum, obtained with a 1400 sec exposure.
The spectrum contains only one prominent emission feature, making the redshift determination ambiguous. If the Quaia redshift is approximately correct, the feature is probably the blended Mg~II $\lambda\lambda 2795, 2802$ doublet. Fitting the two lines yields $z_{\rm spec}=0.993\pm0.001$. Deeper spectroscopic observations are required to confirm the identification.

\subsection{J183000+132430}

GB6 J183000+132430 (R.A. = 18:30:00.76, decl. = 13:24:14.3) is offset by 14 mas from an optical source with $r=18.69$~mag in PS1 DR2 (see Fig.~\ref{fig:grid1}). Reported redshifts include the photometric values of $z=0.335101$ from QZO and $z=1.24513$ from CatGlobe, as well as the spectroscopic value $z_{\rm spec}=0.6\pm0.2$ from Quaia. Our 1400 sec exposure yielded a spectrum with a mean S/N of approximately 4. We could not identify any emission lines.

\subsection{J183809+361307}

GB6 J183809+361307 (R.A. = 18:38:09.12, decl. = 36:13:17.5) is offset by 38 mas from an optical source with $r=18.91$~mag in PS1 DR2 (see Fig.~\ref{fig:grid1}). QZO, CatGlobe, and DESI LS DR8 report photometric redshifts of $z=0.67827$, $z=0.939982$, and $z=0.749\pm0.239$, respectively. OCARS reports a spectroscopic redshift from Quaia $z_{\rm spec}=0.96\pm0.06$. Because of an acquisition error, the source was positioned just outside the slit. We therefore did not obtain a usable spectrum and could not verify the existing redshift estimates.

\subsection{J184451+570945} \label{sec:J1844}

GB6 J184451+570945 (R.A. = 18:44:50.97, decl. = 57:09:38.6) is offset by 73 mas from an optical source with $r=18.09$~mag in PS1 DR2 (see Fig.~\ref{fig:grid2}). Several inconsistent redshifts have been reported. QZO and CatGlobe give photometric redshifts of 0.541944 and 1.07333, respectively, whereas DESI DR1 and Quaia report spectroscopic redshifts of $z_{\rm spec}=1.63666\pm0.00003$ and $z_{\rm spec}=0.22\pm0.13$, respectively. We retrieved the DESI DR1 spectrum and found it to be a featureless blue continuum, typical of a BL~Lac object. No emission or absorption lines are detected at the reported redshift (e.g.\ C~IV, C~III], Mg~II, [Ne~V]), even though the S/N is $\approx 20$ per pixel. The DESI redshift comes from a galaxy-template fit and is flagged as good. However, at this redshift the [O~II]~$\lambda3727$ line, which usually sets such fits, falls just outside the DESI wavelength range. In addition, a second, independent DESI DR1 spectrum of the same target gives $z=1.6205$, inconsistent with the first by $\Delta z\approx0.016$. We therefore consider the DESI redshift unreliable. Our 800 sec exposure yielded a spectrum with a mean S/N of approximately 6. We could not identify any emission lines.

\subsection{J185910+313914}

\begin{figure}[ht!]
\plotone{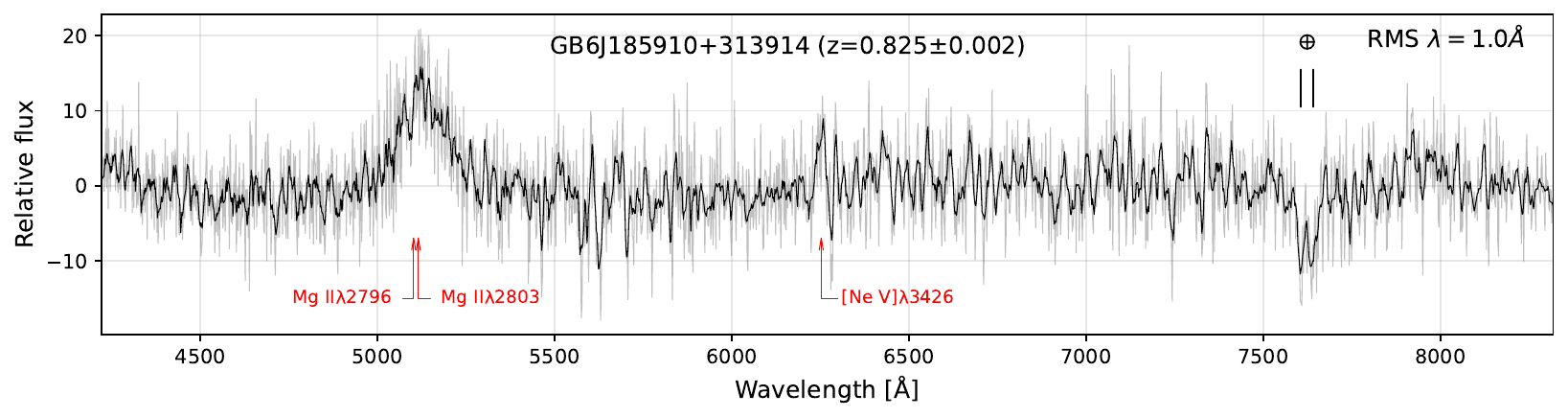}
\caption{Spectrum of GB6 J185910+313914. The lines are identified assuming that the redshift reported by Quaia is approximately correct. The original spectrum is shown in gray, and the smoothed spectrum is shown in black.
\label{fig:J1859}}
\end{figure}

GB6 J185910+313914 (R.A. = 18:59:09.97, decl. = 31:39:21.0) is offset by 35 mas from an optical source with $r=19.19$~mag in PS1 DR2 (see Fig.~\ref{fig:grid2}). OCARS reports the value from Quaia, where $z_{\rm spec}=0.83 \pm 0.04$. CatGlobe reports a photometric redshift of $z=0.894511$. Our spectrum, obtained with a total exposure time of 6000 sec over two nights, is shown in Figure~\ref{fig:J1859}.
The spectrum contains only two prominent emission features, making the redshift determination ambiguous. Assuming that the Quaia redshift is approximately correct, the broad feature near 5120 \AA\ is probably the blended Mg~II $\lambda\lambda 2795, 2802$ doublet. A weak emission feature consistent with [Ne~V] $\lambda3426$ at the same redshift supports this interpretation. Fitting the three lines yields $z_{\rm spec}=0.825\pm0.002$. Deeper spectroscopic observations are required to confirm the identifications.

\subsection{J190434+535507} \label{subsec:J1904}

\begin{figure}[ht!]
\plotone{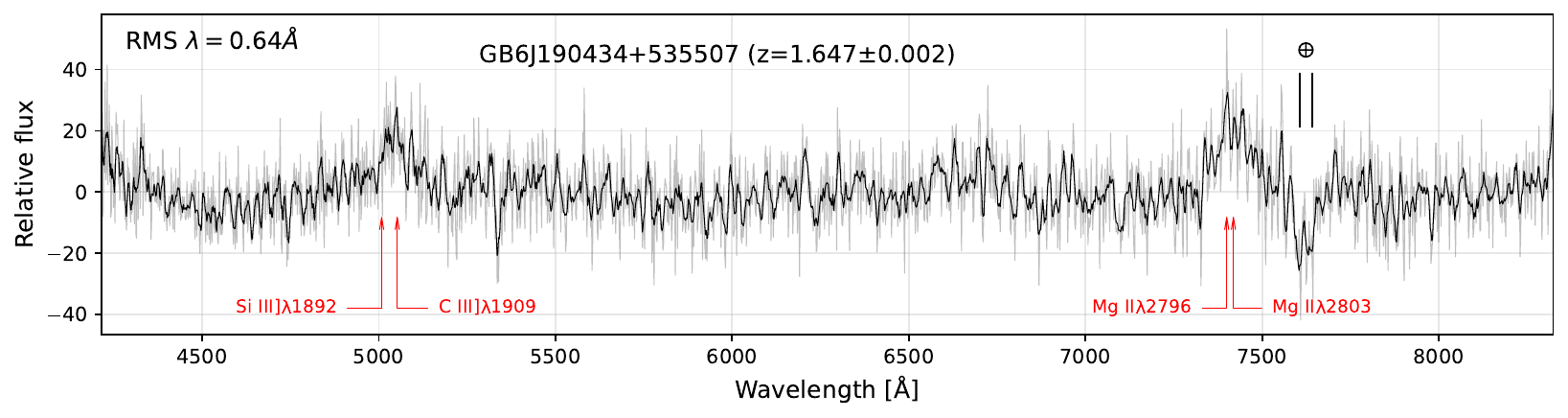}
\caption{Spectrum of GB6 J190434+535507. The original spectrum is shown in gray, and the smoothed spectrum is shown in black.
\label{fig:J1904}}
\end{figure}

GB6 J190434+535507 (R.A. = 19:04:33.84, decl. = 53:55:08.4) is offset by 46 mas from an optical source with $r=19.29$~mag in PS1 DR2 (see Fig.~\ref{fig:grid2}). OCARS reports the value from Quaia, where $z_{\rm spec}=2.37\pm0.05$. CatGlobe and DESI LS DR8 report photometric redshifts of $z=1.77197$ and $z=1.805\pm0.466$, respectively. The recently released SDSS DR20 Catalog \citep{Aghakhanloo2026} lists $z_{\rm spec}=1.6551\pm0.0016$ in the table of visual inspections of DR20 BOSS (Baryon Oscillation Spectroscopic Survey) spectra. Our spectrum, obtained with a total exposure time of 3600 sec over two nights, is shown in Figure~\ref{fig:J1904}.
We identified Si~III] $\lambda1892$, C~III] $\lambda1909$, and Mg~II $\lambda\lambda 2796, 2803$. Fitting these lines yielded $z_{\rm spec}=1.647\pm0.002$. To verify our line identifications, we inspected the SDSS DR20 BOSS spectrum of this source. The two spectra are very similar, except that the BOSS spectrum extends farther into the blue, down to $\approx3800$~\AA, and therefore also covers the strong C~IV $\lambda\lambda 1548, 1551$ doublet; the red wing of this doublet is also visible at the blue edge of our spectrum (Figure~\ref{fig:J1904}). Our redshift differs from the SDSS DR20 value by $\Delta z=0.008$, which is 1.4 times the combined uncertainty. The difference between our redshift and the SDSS DR20 value is within the expected scatter for measurements based on broad, blended emission lines and can be attributed to statistical uncertainties. In contrast, the Quaia redshift of $z_{\rm spec}=2.37\pm0.05$ is inconsistent with both our measurement and the BOSS spectrum and most likely results from a line misidentification in the low-resolution Gaia BP/RP spectrum.

\subsection{J190611+395602}

GB6 J190611+395602 (R.A. = 19:06:11.43, decl. = 39:56:10.1) is offset by 18 mas from an optical source with $G=20.24$~mag in Gaia DR3 (see Fig.~\ref{fig:grid2}). It lies between two brighter sources of $G=15.3$ and $G=16.3$~mag, each approximately 2.6 arcsec away. Both have significant parallaxes and proper motions and are probably foreground stars. Presumably because of blending with these stars, the target is undetected in many surveys (e.g., PS1 DR2) and has no redshift estimate. Our 2200 sec exposure yielded a spectrum with a mean S/N of approximately 4. We could not identify any emission lines.

\subsection{J192110+433331}

GB6 J192110+433331 (R.A. = 19:21:09.94, decl. = 43:33:41.9) is offset by 10 mas from an optical source with $r=19.60$~mag in PS1 DR2 (see Fig.~\ref{fig:grid2}). PS1-STRM gives a photometric redshift of $z=0.36\pm0.06$. Our 5000 sec exposure yielded a spectrum with a mean S/N of approximately 3. We could not identify any emission lines.

\subsection{J193021+585920}

\begin{figure}[ht!]
\plotone{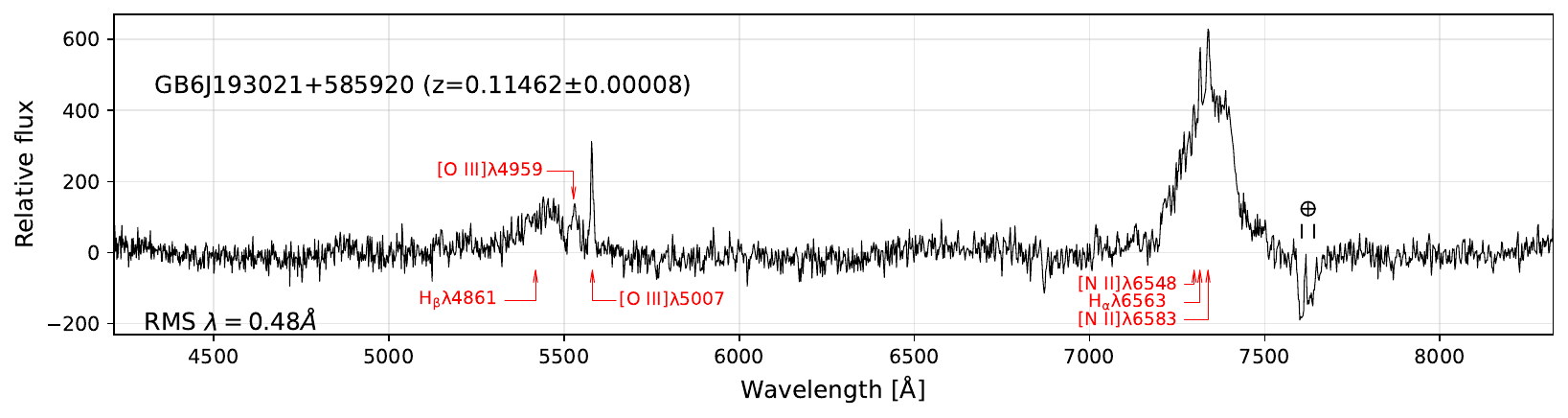}
\caption{Spectrum of GB6 J193021+585920.
\label{fig:J1930}}
\end{figure}

GB6 J193021+585920 (R.A. = 19:30:20.92, decl. = 58:59:11.4) is offset by 44 mas from the center of a resolved, nearly face-on spiral galaxy with $r=18.13$~mag in PS1 DR2 (see Fig.~\ref{fig:grid2}). PS1-STRM, QZO, CatGlobe, and OCARS report photometric redshifts of $z=0.078\pm0.003$, 0.131543, 0.13364, and 0.106, respectively. Figure~\ref{fig:J1930} shows our spectrum from a 1400 sec exposure.
We identified H$_\beta$, [O~III] $\lambda\lambda 4959, 5007$, H$_\alpha$, and [N~II] $\lambda\lambda 6548, 6583$. Fitting these lines yielded $z_{\rm spec}=0.11463\pm0.00008$, broadly consistent with the median of the available photometric estimates. The identification of the emission lines is unambiguous, whereas the photometric redshift estimates show substantial scatter. This inconsistency most likely reflects limitations or failures in the photometric redshift estimation methods.

\subsection{J195141+480145} \label{sec:J1951}

\begin{figure}[ht!]
\plotone{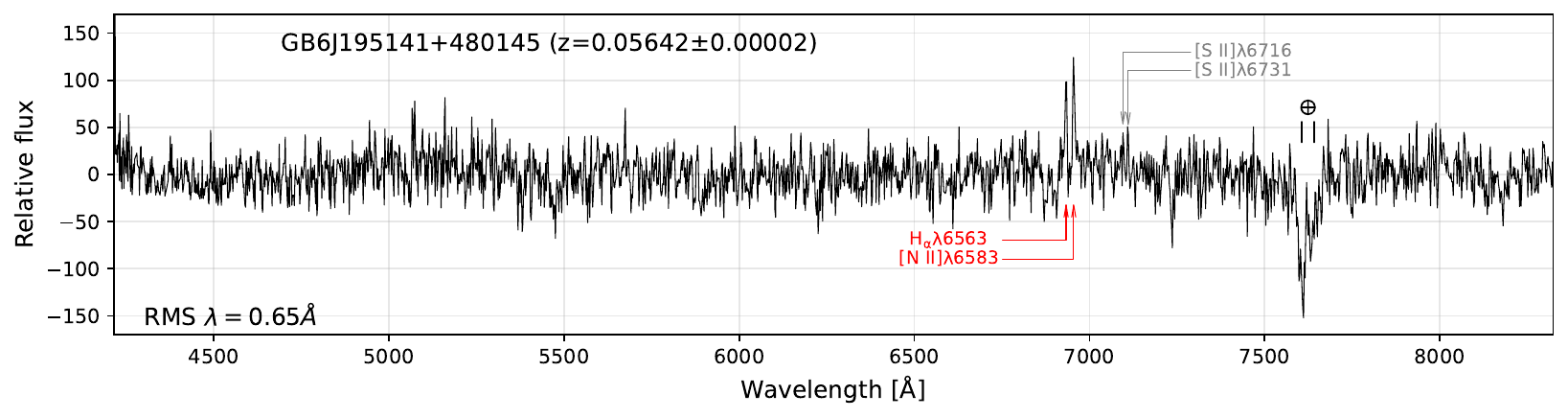}
\caption{Spectrum of GB6 J195141+480145. The lines indicated in red were used for the redshift determination.
\label{fig:J1951}}
\end{figure}

GB6 J195141+480145 (R.A. = 19:51:41.60, decl. = 48:01:41.4) is offset by 70 mas from an optical source with $r=17.36$~mag in PS1 DR2 (see Fig.~\ref{fig:grid2}). PS1-STRM gives a photometric redshift of $0.0210\pm0.0026$. We analyzed another dataset for this source in Paper~I and measured $z_{\rm spec}=0.05586\pm0.00002$. The new spectrum, obtained with a 600 sec exposure, is shown in Figure~\ref{fig:J1951}. The mean S/N is approximately 9.
The new spectrum was obtained with an exposure time eight times shorter than that used in Paper~I. Consequently, only H$_\alpha$ and [N~II] $\lambda6583$ are clearly detected above the noise. Using these lines, we measured $z_{\rm spec}=0.05642\pm0.00002$. The [S~II] $\lambda\lambda 6716, 6731$ doublet is also present but is too weak to use for the redshift determination.

The redshifts reported in Paper~I were not corrected to the Solar System barycenter. This correction is relevant primarily for measurements with uncertainties below $10^{-4}$. J195141+480145 is the only source in Paper~I with an uncertainty below this threshold. After applying the barycentric correction, the Paper~I redshift becomes $z_{\rm spec}=0.05587\pm0.00002$. The two spectroscopic measurements differ by $5.5\times10^{-4}$, an order of magnitude larger than their estimated $1\sigma$ uncertainties. Because all detected emission lines are narrow and the interval between the observations is much shorter than the characteristic dynamical timescale of the narrow-line region, intrinsic changes in the emitting region are unlikely to explain this discrepancy. Systematic wavelength calibration uncertainties are a more likely cause. To asses these uncertainties, we measured three strong atmospheric emission lines  [O~I] $\lambda5577.34$, [O~I] $\lambda6300.30$, and OH $\lambda6863.955$ \citep{Osterbrock1996} in the Skinakas and CAHA spectra and compared their measured wavelengths with their laboratory values. The mean offset for Skinakas is $-0.4$~\AA, with a standard deviation of $2.4$~\AA. For CAHA, the mean offset is smaller $-0.07$~\AA, with a standard deviation of $0.54$~\AA. The larger scatter in the Skinakas measurements likely reflects the asymmetric line profiles, which can cause Gaussian-fit centroids to differ from the peak pixels by approximately one pixel. The $2.4$~\AA\ scatter in the Skinakas sky-line offsets corresponds to a redshift uncertainty of approximately $\sigma_z=0.00037$ and provides an empirical estimate of the wavelength-calibration uncertainty, substantially larger than the formal uncertainty in the line-centroid measurements. This systematic uncertainty can to account for the difference between the two spectroscopic redshifts. We therefore adopt the mean of the CAHA and Skinakas measurements, $z_{\rm spec}=0.0562\pm0.0003$, as our best estimate for J195141+480145, where the uncertainty reflects the dominant systematic uncertainty.

\subsection{J204011+171259} \label{subsec:J2040}

\begin{figure}[ht!]
\plotone{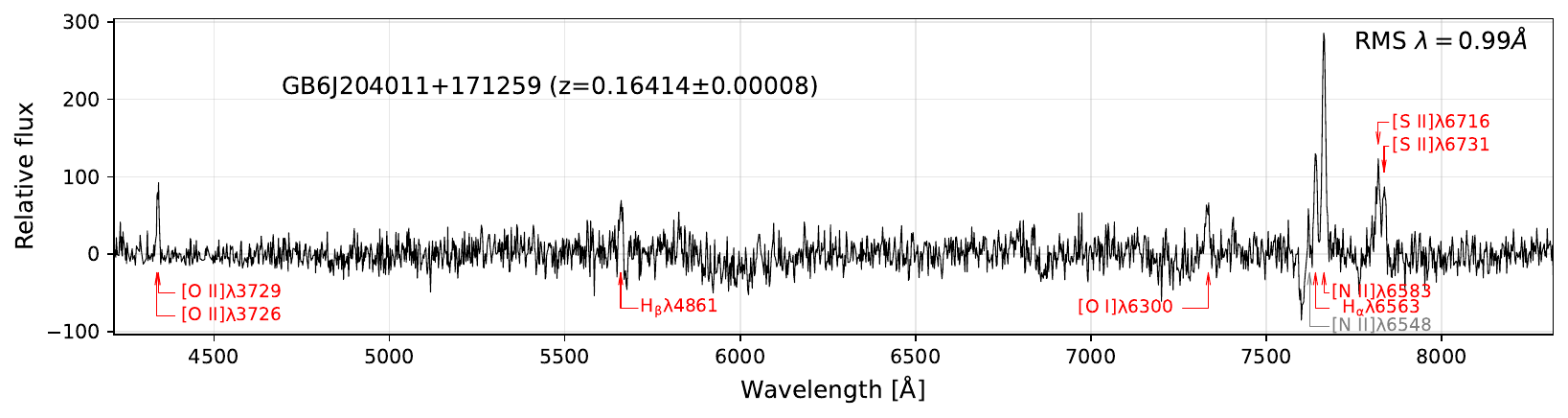}
\caption{Spectrum of GB6 J204011+171259. Only the lines marked in red were used for the redshift determination.
\label{fig:J2040}}
\end{figure}

GB6 J204011+171259 (R.A. = 20:40:09.78, decl. = 17:13:04.0) is offset by 107 mas from an optical source with $r=18.87$~mag in PS1 DR2 (see Fig.~\ref{fig:grid2}). PS1-STRM gives a photometric redshift of $0.078\pm0.016$. Figure~\ref{fig:J2040} shows our spectrum from a 2400 sec exposure. The mean S/N per pixel is approximately 5 and reaches 16 in the strongest line.
We identified several narrow lines: [O~II] $\lambda\lambda 3726, 3729$, H$_\beta$, [O~I] $\lambda6300$, [N~II] $\lambda\lambda 6548, 6583$, H$_\alpha$, and [S~II] $\lambda\lambda 6716, 6731$. Because the fitted centroid of [N~II] $\lambda6548$ had a large uncertainty, we excluded this line from the redshift calculation. The remaining lines yielded a combined redshift of $z_{\rm spec}=0.16414\pm0.00008$. This value is approximately twice the photometric estimate, and the difference exceeds five times the reported photometric uncertainty. This large discrepancy most likely reflects a catastrophic failure of the photometric redshift estimation algorithm.

\subsection{J212235+341344}

\begin{figure}[ht!]
\plotone{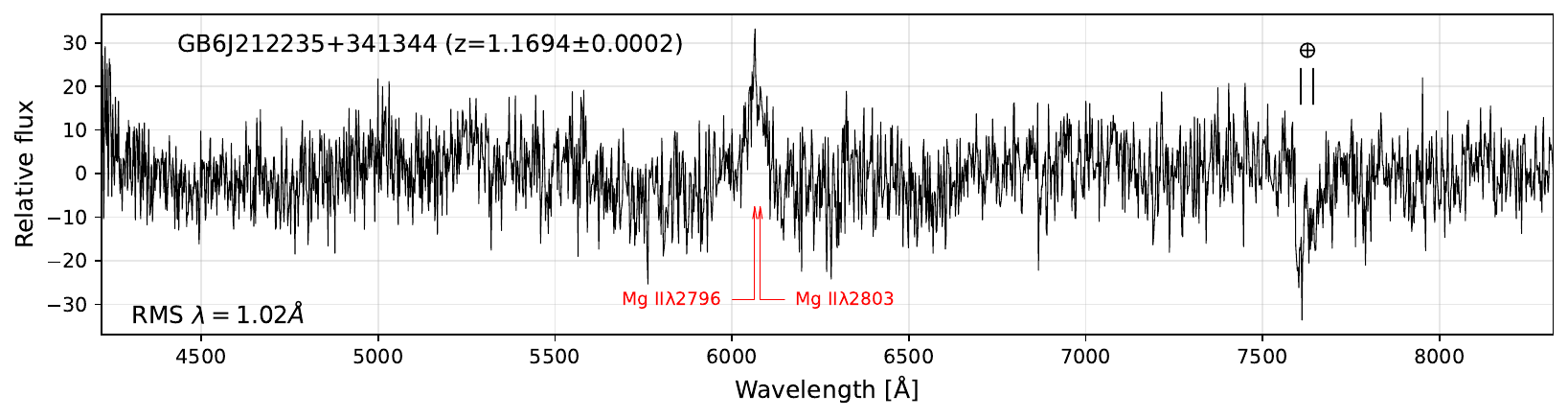}
\caption{Spectrum of GB6 J212235+341344. The lines are identified under the assumption that the redshift reported by Quaia is approximately correct.
\label{fig:J2122}}
\end{figure}

GB6 J212235+341344 (R.A. = 21:22:34.22, decl. = 34:13:50.3) is offset by 36 mas from an optical source with $r=18.91$ mag in PS1 DR2 (see Fig.~\ref{fig:grid2}). QZO and CatGlobe give photometric redshifts of 1.34893 and 1.15955, respectively. OCARS reports the value from Quaia, where $z_{\rm spec}=1.2\pm0.1$. Our spectrum, combined from observations on two nights with a total exposure time of 4800 sec, is shown in Figure~\ref{fig:J2122}.
Assuming that the Quaia redshift is approximately correct, the only prominent emission feature is consistent with the blended Mg~II $\lambda\lambda 2795, 2802$ doublet. Fitting two Gaussian components to this feature yields $z_{\rm spec}=1.1694\pm0.0002$.

\subsection{J220312+675043}

GB6 J220312+675043 (R.A. = 22:03:12.63, decl. = 67:50:47.7) is offset by 16 mas from an optical source with $G=20.14$~mag in Gaia DR3 (see Fig.~\ref{fig:grid2}), located 1.5 arcsec from a source of $G=18.99$ mag that is probably a star, as indicated by its significant proper motion. No redshift estimates are available for the target. Our spectrum, obtained by combining observations from two nights with a total exposure time of 6500 sec, is heavily contaminated by the nearby star. We therefore could not identify any emission lines.

\subsection{J232459+344430}

GB6 J232459+344430 (R.A. = 23:24:59.73, decl. = 34:44:35.9) is offset by 67 mas from an optical source with $r=18.49$~mag in PS1 DR2 (see Fig.~\ref{fig:grid2}). CatGlobe and DESI LS DR10 report photometric redshifts of $z=2.20809$ and $z=2.25\pm0.51$, respectively. OCARS reports the value from Quaia, where $z_{\rm spec}=2.20\pm0.11$. Our spectrum, obtained by combining observations from two nights with a total exposure time of 4600 sec, contains no identifiable emission lines.

\section{Discussion} \label{sec:discussion}

\subsection{Redshift status of the SMILE sample} \label{subsec:zstatus}

Public redshift information for the SMILE sample is growing rapidly thanks to large spectroscopic and photometric surveys. At the start of the project, four years ago, 1167 of the 4968 sources had no redshift in any catalog. This number has since decreased to 481. At present, 3541 sources (71\%) have at least one spectroscopic redshift, 946 (19\%) have only photometric estimates, and 481 (10\%) have no redshift at all.

The values reported by different catalogs are, however, often inconsistent. For each source we computed the median of all spectroscopic redshifts and, separately, the median of all photometric redshifts found in the catalogs listed in Section~\ref{sec:Intro}, using a $1\arcsec$ cross-matching radius. For 398 sources, the spectroscopic values alone have a standard deviation larger than 0.05. Of the 3506 sources with both spectroscopic and photometric estimates, 788 have median values that differ by more than 0.3, and 263 by more than $0.3(1+z_{\rm spec})$. Sources discussed in Sections~\ref{sec:J1844}, \ref{subsec:J1904} and \ref{subsec:J2040} are examples of such conflicts. A catalog redshift therefore cannot be taken at face value, even when it is labeled spectroscopic, and sources with contradictory values remain targets for dedicated spectroscopy.

\begin{figure}[ht!]
\centering
\includegraphics[width=0.5\textwidth]{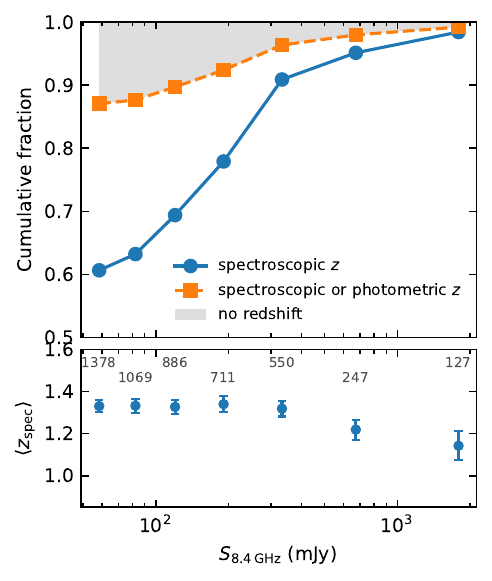}
\caption{Top: redshift completeness of the SMILE sample as a function of the 8.4~GHz flux density. The solid line shows the fraction of sources with spectroscopic redshifts, and the dashed line shows the fraction with spectroscopic or photometric redshifts. The shaded area corresponds to sources without any redshift. Bottom: mean spectroscopic redshift in the same flux-density bins, with the standard error of the mean. The numbers give the total number of sources in each bin.
\label{fig:completeness}}
\end{figure}

Figure~\ref{fig:completeness} shows how the redshift completeness depends on the 8.4~GHz flux density. The fraction of sources with a spectroscopic redshift increases from 61\% at 50--70~mJy to 91\% at 250--500~mJy and 98\% above 1~Jy, while the fraction without any redshift decreases from 13\% to 1\%. In contrast, the mean spectroscopic redshift is almost independent of flux density: it remains at $\langle z_{\rm spec}\rangle \approx 1.33$ from 50 to 500~mJy and decreases only for the brightest sources, to $1.22\pm0.05$ at 0.5--1~Jy and $1.14\pm0.07$ above 1~Jy. Thus, although the completeness drops by almost 40 percentage points toward the faint end of the sample, the redshift distribution of the sources that do have spectroscopic redshifts does not change.

\begin{figure}[ht!]
\centering
\includegraphics[width=0.5\textwidth]{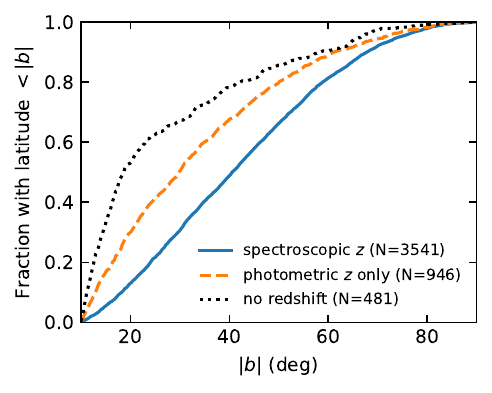}
\caption{Cumulative distributions of the absolute Galactic latitude for SMILE sources with spectroscopic redshifts, with photometric redshifts only, and without any redshift.
\label{fig:latitude}}
\end{figure}

The sources without spectroscopic redshifts are not distributed uniformly on the sky. Figure~\ref{fig:latitude} shows the cumulative distributions of Galactic latitude (CLASS does not include sources at $|b|<10\dg$; \citealt{Myers2003}). Of the sources without any redshift, 53\% lie at $|b|<20\dg$, compared with 30\% of the sources with only photometric redshifts and 13\% of those with spectroscopic redshifts. Consequently, the spectroscopic completeness is only 46\% at $10\dg<|b|<20\dg$, but 82\% at $|b|>45\dg$. Several factors contribute to this deficit. Many extragalactic surveys avoid the Galactic plane, Galactic extinction makes the optical counterparts fainter, and crowding and bright foreground stars hamper source detection and photometry. Targets of this work illustrate the last point: in 9 of the \NTOT{} sources observed at CAHA, a bright neighbor or artifacts from a very bright star lie close to the radio position (Figures~\ref{fig:grid1} and \ref{fig:grid2}), which may affect the detection of the counterpart and its catalog measurements.

Intrinsic properties also play a role. Only two of our targets, J183000+132430 and J184451+570945, are listed as BL Lac objects in the Roma-BZCAT \citep{Massaro2015}, and in neither of them did we detect spectral lines. Roma-BZCAT is, however, not complete at the flux densities of the SMILE sample, and some of the other sources without detected lines may also be BL Lac objects, whose optical spectra are dominated by a featureless synchrotron continuum.

\begin{figure}[ht!]
\centering
\includegraphics[width=0.5\textwidth]{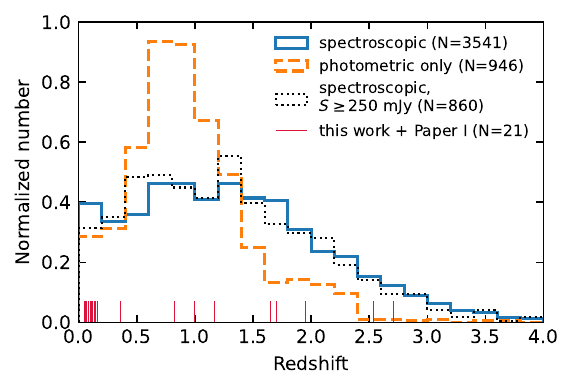}
\caption{Normalized redshift distributions of SMILE sources with spectroscopic redshifts (solid), with only photometric redshifts (dashed), and with spectroscopic redshifts and $S_{8.4}\geq250$~mJy (dotted). For sources with several catalog values, the median is used.
\label{fig:zdist}}
\end{figure}

Figure~\ref{fig:zdist} compares the redshift distribution of the sources with spectroscopic redshifts with that of the sources with only photometric redshifts. The spectroscopic distribution has a median of 1.24 and an interquartile range of 0.68--1.83. For the subsample with $S_{8.4}\geq250$~mJy, which is 91--98\% complete, the distribution is very similar (median 1.19, interquartile range 0.63--1.77). The photometric redshifts are lower, with a median of 0.88 and an interquartile range of 0.62--1.21. Part of this difference is caused by the photometric estimates themselves: for the sources that have both types of redshifts, the median photometric value (1.08) is lower than the median spectroscopic value (1.23), and the photometric distribution is narrower. Part of it may be real, because the sources with only photometric redshifts are fainter and more often host-dominated (Section~\ref{subsec:mags}).

Taken together, Figures~\ref{fig:completeness}--\ref{fig:zdist} suggest that the sources without spectroscopic redshifts probably follow a redshift distribution similar to that of the spectroscopic sample. The mean spectroscopic redshift does not change between flux-density ranges where the completeness is 61\% and 91\%, and the nearly complete bright subsample has the same redshift distribution as the full spectroscopic sample. A strong excess of a particular redshift range among the missing sources would therefore require a population that appears only below $\sim$250~mJy and leaves no trace in the identified sources at the same flux densities. At the same time, the large fraction of missing redshifts at low Galactic latitudes indicates that many of these sources lack redshifts because of external, technical reasons (survey footprints, extinction, crowding, and bright nearby stars) rather than because of their intrinsic properties.

\subsection{Optical magnitudes of sources with and without redshifts} \label{subsec:mags}

\begin{figure*}
\centering
\includegraphics[width=0.65\textwidth]{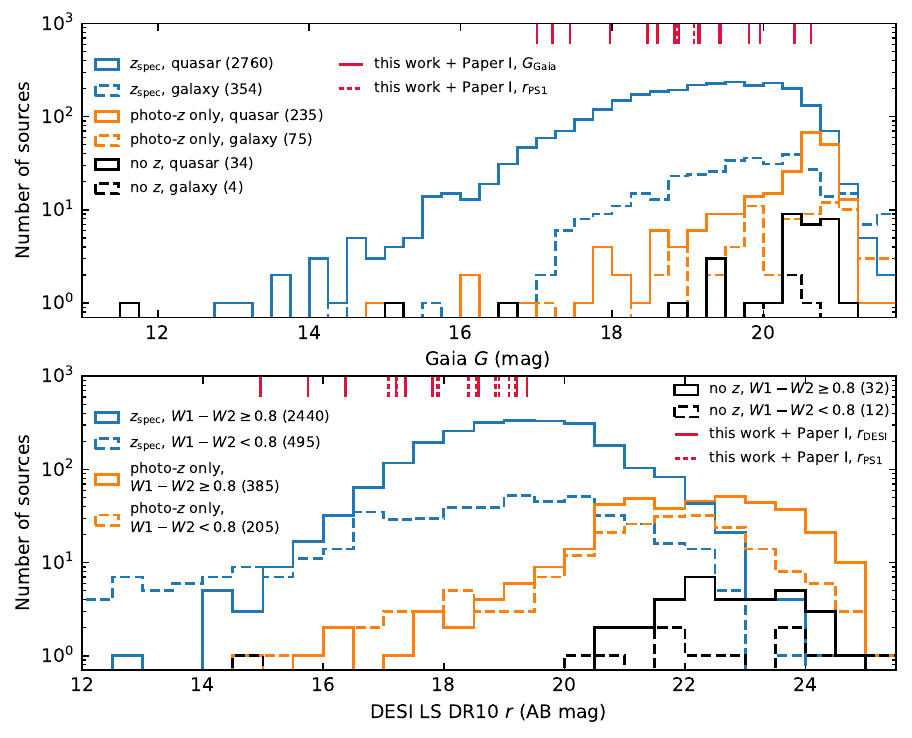}
\caption{Optical magnitude distributions of the SMILE sample. Top: Gaia DR3 $G$ magnitudes. Solid and dashed lines show quasar-like and galaxy-like sources according to the Gaia Discrete Source Classifier. Bottom: DESI Legacy Imaging Surveys DR10 $r$ magnitudes. Solid and dashed lines show AGN-dominated ($W1-W2\geq0.8$, Vega) and host-dominated ($W1-W2<0.8$) sources. Colors indicate sources with spectroscopic redshifts (blue), photometric redshifts only (orange), and no redshift (black); the number of sources in each group is given in the legend. Red ticks mark the sources with emission or absorption lines detected in this work and in Paper~I, at their Gaia $G$ (top) or DESI $r$ (bottom) magnitudes. Dashed ticks show PS1 DR2 $r$ magnitudes for sources without Gaia or DESI counterparts.}
\label{fig:mags}
\end{figure*}

To understand which part of the SMILE sample remains without spectroscopic redshifts, we cross-matched all 4968 sources with Gaia DR3 \citep{GaiaDR3} and the DESI Legacy Imaging Surveys DR10 \citep{Dey2019}, adopting a matching radius of $1\arcsec$ around the VLA positions. Gaia covers the whole sky, but only down to $G \approx 21$~mag, and provides counterparts for 3480 sources (70\%). The Legacy Surveys reach $r \approx 23.5$--24~mag but do not cover low Galactic latitudes. Therefore, only 3934 sources lie within their footprint, and 3752 of them have a counterpart. Figure~\ref{fig:mags} shows the resulting magnitude distributions, separately for sources with spectroscopic redshifts, with photometric redshifts only, and without any redshift.

In each panel we further divide the sources into two broad classes. For Gaia we use the probabilities of the Discrete Source Classifier \citep{Delchambre2023}, assigning a source to the quasar-like class when its quasar probability exceeds its galaxy probability, and to the galaxy-like class otherwise. For the Legacy Surveys we use the WISE \citep{Wright2010} $W1-W2$ color (3.4 and 4.6~$\mu$m) from the forced photometry of unWISE images at the positions of the optical sources \citep{Lang2016}. In normal galaxies the emission at these wavelengths is dominated by starlight on the Rayleigh--Jeans tail, giving $W1-W2 \approx 0$. In AGNs, hot dust heated by the nucleus, and in blazars also the synchrotron continuum, produce a rising power-law spectrum and a red color. Following the convention of \cite{Stern2012}, we consider sources with $W1-W2 \geq 0.8$ to be AGN-dominated and the remaining sources to be host-dominated. This criterion separates nucleus- and host-dominated mid-infrared emission rather than quasars and galaxies in the optical sense. Because the photometry is forced at the optical positions, the WISE color is available for 99\% of the sources with a DESI $r$ magnitude.

Figure~\ref{fig:mags} shows that sources without spectroscopic redshifts are systematically fainter. The median DESI $r$ magnitude is 19.3 for sources with spectroscopic redshifts, but 22.1 and 22.5 for sources with only photometric or no redshifts. The sources for which we detected spectral lines in this work and in Paper~I all have $r \lesssim 19.4$~mag. They are brighter than nearly all of the remaining sources in the DESI LS DR10 footprint. Host-dominated sources make up 35\% of the photometric-redshift sources but only 17\% of the spectroscopic ones. This is consistent with a population of galaxy-dominated objects at intermediate redshifts whose absorption-line spectra are beyond the reach of 1--2~m telescopes. The sources with no redshift at all are the hardest case: only 86 of 481 have an optical counterpart in either catalog, owing to faintness and to their concentration at low Galactic latitudes, and most of those detected are AGN-dominated in the mid-infrared. Gaia $G$ magnitudes should be used with caution for extended hosts, because they can severely underestimate the total flux. For example, the host of J222252+144119 from Paper~I (a S\'ersic profile with an effective radius of $6\farcs3$ in the Legacy Surveys) has $r=15.0$~mag but $G=20.4$~mag.

\subsection{Strategy for the remaining sources} \label{subsec:strategy}

The results above define the role of 1--2~m class telescopes in the SMILE redshift effort. Most of the sources that still lack spectroscopic redshifts have $r\gtrsim21$~mag and are out of reach of these telescopes. We will therefore use them for targeted observations of sources that are bright enough ($r\lesssim19.5$~mag) and of particular interest: (1) sources with bright neighbors or confused optical identifications, for which automated survey pipelines are likely to fail; (2) sources with conflicting catalog redshifts; and (3) millilens candidates, CSO candidates, and other peculiar objects identified from our VLBI morphological classification, for which a reliable redshift is essential.

For the bulk of the faint sources we will rely on ongoing and upcoming surveys. In the northern sky, these include the WEAVE surveys at the William Herschel Telescope \citep{Jin2024}, future DESI data releases, the Euclid Wide Survey with its near-infrared photometry and slitless spectroscopy \citep{Mellier2025}, the all-sky near-infrared spectrophotometry of SPHEREx \citep{Dore2014}, and the narrow-band surveys J-PLUS and J-PAS \citep{Cenarro2019,Benitez2014}. Near-infrared data are particularly important for the host-dominated sources at intermediate redshifts, whose strongest stellar features move out of the optical window. SPHEREx also covers the low Galactic latitudes, where most of the sources without any redshift are located. In addition, the 4MOST surveys \citep{deJong2019} will cover the southern edge of our sample: 1430 SMILE sources lie at declinations below $+15\dg$, including 240 with only photometric redshifts and 123 without any redshift.

\subsection{Implications for SMILE} \label{subsec:implications}

The redshift incompleteness of flat-spectrum radio samples has long been recognized as a limitation for statistical lensing studies. \citet{Marlow2000} obtained spectra of 42 CLASS sources with 5~GHz flux densities of 25--50~mJy and reached 64\% completeness, with $\langle z\rangle=1.27$. Their spectra separated into broad-line quasars at $z>1$ and narrow-line galaxies at $z<0.5$, and they suggested that the unidentified sources may be drawn from a different population, possibly at higher redshifts. \citet{Munoz2003} extended this work to a 3--20~mJy sample of 33 sources, of which 14 (42\%) had measured redshifts, and found a lower mean redshift, $\langle z\rangle\approx0.75$. They also showed that the fraction of flat-spectrum sources identified as quasars decreases from $\sim$80\% at 1~Jy to $\sim$10\% at 10~mJy, while the mean redshift remains nearly constant at $\langle z\rangle\approx1.1$ for samples fainter than 1~Jy. If the missing redshifts in SMILE belonged predominantly to a distinct population, for example galaxies at intermediate redshifts, the lensing optical depth would be biased.

The SMILE sample is in a much more favorable situation. Its flux-density limit is higher than those of the samples of \citet{Marlow2000} and \citet{Munoz2003}, by factors of $\sim$2 and $\sim$10, respectively, and its spectroscopic completeness (71\%, or 90\% including photometric redshifts) is higher. Moreover, with almost 5000 sources we can test directly whether the redshift distribution changes with flux density. As shown in Section~\ref{subsec:zstatus}, the mean spectroscopic redshift does not change with flux density over the range where the completeness falls from 91\% to 61\%, and a large part of the incompleteness is explained by external factors. We therefore do not expect a significant bias in the SMILE results. However, the sources with only photometric redshifts are fainter and more often host-dominated, and some excess of galaxies at intermediate redshifts among them cannot be excluded. A quantitative assessment of how such an excess would affect the SMILE lensing statistics will be presented in a separate paper. The most direct test would be spectroscopy of a random subsample of about 50 sources without spectroscopic redshifts with 4--10~m class telescopes, including near-infrared spectroscopy where needed, which would measure their redshift distribution empirically.

\section{Conclusions} \label{sec:conclusions}

We have presented the second phase of our targeted spectroscopic follow-up campaign of the SMILE sample, focusing on flat-spectrum, radio-loud AGNs that previously lacked secure spectroscopic redshifts. Using the 2.2 m telescope at CAHA, we obtained optical spectra and determined spectroscopic redshifts for \NGOOD{} of the \NTOT{} sources observed. For four sources, these are the only available spectroscopic redshifts. Table~\ref{tab:results} summarizes our measurements and spectroscopic redshifts published after our observing campaign.
\begin{deluxetable*}{lcccccccc}
\tablewidth{0pt}
\tablecaption{Spectroscopic Redshift Measurements\label{tab:results}}
\tablehead{\colhead{Source} & \colhead{R.A. (J2000)} & \colhead{Decl. (J2000)} & \colhead{Date} & \colhead{Mag.} & \colhead{$z_{\rm spec}$} & \colhead{Other $z_{\rm spec}$} & \colhead{\begin{tabular}{@{}c@{}}Other $z_{\rm spec}$\\[-2pt]Reference\end{tabular}} & \colhead{\begin{tabular}{@{}c@{}}OCARS\\[-2pt]Class\end{tabular}} \\
                 & \colhead{hh:mm:ss}   & \colhead{dd:mm:ss}    &      &  &      &                   &  & 
}
\startdata
J000653+413513 & 00:06:53.31 & 41:35:11.5 & 16-08-23           & r=19.08        &  $0.1469\pm0.0003$  & - & - & G\\
J002322+253919 & 00:23:23.01 & 25:39:18.0 & 12-08-23           & r=20.25$^{a}$  &  -  & - & - & V\\
J014738+485940 & 01:47:37.78 & 48:59:37.5 & 11-08-23           & G=19.04$^{b}$  &  -  & - & - & AL\\
J033818+224346 & 03:38:17.82 & 22:43:36.0 & 15-01-24           & r=18.86        &  $0.3629\pm0.0005$  & $0.37\pm0.06$ & 2 & AQ\\
J063352+393955 & 06:33:52.12 & 39:39:50.7 & 12-01-24           & r=17.80        &  $0.35890\pm0.00008$  & $0.4\pm0.1$ & 2 & V\\
J063651+693032 & 06:36:52.24 & 69:30:33.7 & 12-01-24           & r=19.40        &  -  & $0.40632 \pm 0.00006$ & 1 & G\\
J070433+263815 & 07:04:33.26 & 26:38:12.1 & 15-01-24           & G=19.00$^{c}$  &  -  & - & - & G\\
J172421+164826 & 17:24:21.40 & 16:48:19.0 & 12-08-23, 17-08-23 & r=22.42        &  -  & $1.0356\pm0.0003$ & 1 & V\\
J173142+172517 & 17:31:43.18 & 17:25:28.9 & 17-07-23           & r=18.15        &  -  & - & - & V\\
J174752+144759 & 17:47:52.40 & 14:48:36.3 & 17-07-23           & G=19.29$^{d}$ &  -  & - & - & V\\
J175818+143008 & 17:58:19.19 & 14:29:56.8 & 17-07-23           & r=19.19        &  -  & - & - & G\\
J180837+061203 & 18:08:37.04 & 06:12:02.3 & 12-08-23           & r=17.09        &  $0.0502 \pm 0.0004^{\ast}$  & - & - & G\\
\multirow{2}{*}{J181549+341714} & \multirow{2}{*}{18:15:50.06} & \multirow{2}{*}{34:17:42.2} & \multirow{2}{*}{12-08-23, 17-08-23} & \multirow{2}{*}{r=19.46} & \multirow{2}{*}{$2.707\pm0.003$} & $2.7047\pm 0.0001$ & 1 & AQ\\
                                &                              &                             &                                     &                          &                                  & $2.7129$           & 3 & AQ\\
J182933+373606 & 18:29:33.50 & 37:36:07.5 & 17-07-23           & r=18.39        &  $0.993\pm0.001^{\ast}$  & $1.0\pm0.08$ & 2 & V\\
J183000+132430 & 18:30:00.76 & 13:24:14.3 & 17-07-23           & r=18.69        &  -  & $0.6\pm0.2$ & 2 & AL\\
J183809+361307 & 18:38:09.12 & 36:13:17.5 & 17-07-23           & r=18.91        &  -  & - & - & G\\
\multirow{2}{*}{J184451+570945} & \multirow{2}{*}{18:44:50.97} & \multirow{2}{*}{57:09:38.6} & \multirow{2}{*}{17-07-23}  & \multirow{2}{*}{r=18.09} & \multirow{2}{*}{-}  & $1.63666\pm0.00003$ & 1 & AL\\
                                &                              &                             &                            &                          &                     & $0.22\pm0.13$       & 2 & AL\\
J185910+313914 & 18:59:09.97 & 31:39:21.0 & 17-07-23, 13-06-24 & r=19.19        &  $0.825\pm0.002^{\ast}$  & $0.83\pm0.04$ & 2 & V\\
\multirow{2}{*}{J190434+535507} & \multirow{2}{*}{19:04:33.84} & \multirow{2}{*}{53:55:08.4} & \multirow{2}{*}{11-08-23}  & \multirow{2}{*}{r=19.29} & \multirow{2}{*}{$1.647\pm0.002$}  & $2.37\pm0.05$ & 2 & V\\
                                &                              &                             &                            &                          &                                   & 1.6551        & 4 & V\\
J190611+395602 & 19:06:11.43 & 39:56:10.1 & 12-08-23           & G=20.24$^{c}$ &  -  & - & - & G\\
J192110+433331 & 19:21:09.94 & 43:33:41.9 & 13-06-24           & r=19.60        &  -  & - & - & V\\
J193021+585920 & 19:30:20.92 & 58:59:11.4 & 12-08-23           & r=18.14        & $0.11463\pm0.00008$  & - & - & G\\
J195141+480145 & 19:51:41.60 & 48:01:41.4 & 11-08-23           & r=17.36        & $0.05646\pm0.00007$  & $0.05587\pm0.00002^\dagger$ & 5 & G\\
J204011+171259 & 20:40:09.78 & 17:13:04.0 & 11-08-23           & r=18.87        & $0.16414\pm0.00008$  & - & - & G\\
J212235+341344 & 21:22:34.22 & 34:13:50.3 & 11-08-23, 17-08-23 & r=18.91        & $1.1694\pm0.0002^{\ast}$    & $1.2\pm0.1$ & 2 & V\\
J220312+675043 & 22:03:12.63 & 67:50:47.7 & 12-08-23, 16-08-23 & G=20.14$^{c}$  &  -  & - & - & V\\
J232459+344430 & 23:24:59.73 & 34:44:35.9 & 11-08-23, 16-08-23 & r=18.49        &  -  & $2.20\pm0.11$ & 2 & V\\
\enddata
\tablecomments{(a) The radio source lies at the edge of the galaxy - the radio and optical sources are probably distinct. (b) The source is absent from Pan-STARRS. (c) The blended source is resolved only by Gaia. (d) The source is absent from Pan-STARRS because of a nearby bright star. External redshift references are (1) DESI DR1 \citep{Karim2025}; (2) Quaia \citep{StoreyFisher2024}; (3) the LAMOST Quasar Survey \citep{Jin2023}; (4) the SDSS DR20 quasar spectral-property catalog \citep{Aghakhanloo2026}; and (5) Paper~I. Magnitudes are from Pan-STARRS (PS1) DR2 \citep{Magnier2020} and may differ from the PS1 DR1 values used to select the observing sample. The classes follow OCARS: ``G'' denotes a radio galaxy, ``AL'' denotes a BL Lac object, ``AQ'' denotes a quasar, and ``V'' denotes a visual source. An "$^\ast$" marks a redshift based on a tentative line identification that requires deeper observations for confirmation. The "$^\dagger$" refers to the measurement discussed in Section~\ref{sec:J1951}.}
\end{deluxetable*}

We compared our measurements with previously available spectroscopic and photometric redshift estimates. Overall, our measurements agree well with published spectroscopic values. In contrast, the photometric estimates for several sources differ markedly among catalogs, underscoring the importance of spectroscopic follow-up for constraining source distances.

\section{Data availability} \label{sec:data}

The continuum-subtracted spectra (in relative flux units) all sources discussed in this work for which spectra could be obtained are available through Harvard Dataverse at \url{https://doi.org/10.7910/DVN/FTWR3K}. There we also provide VLASS (Very Large Array Sky Survey) 2--4 GHz (3 GHz) Quick Look images, with a beam size of $\sim 2.5''$, overlaid on the optical finding charts presented in Appendix~\ref{app:a}.

\begin{acknowledgments}
C.C., D.B., and V.M. acknowledge support from the European Research Council (ERC) under the Horizon ERC Grants 2021 program (grant agreement No. 101040021). A.F. was funded by the European Union through ERC-2022-STG BOOTES (grant agreement No. 101076343). V.M. acknowledges financial support from the Bando Ricerca Fondamentale INAF 2023, Large Program 1.05.23.01.06 (``The XRISM-to-XIFU (X2X) Agreement and Beyond: Entering a New Era of High-Resolution X-Ray Spectroscopy''). I.A. acknowledges financial support from the Spanish "Ministerio de Ciencia e Innovaci\'on" (MCIN/AEI/ 10.13039/501100011033) through the Center of Excellence Severo Ochoa award for the Instituto de Astrof\'isica de Andaluc\'ia-CSIC (CEX2021-001131-S) and through grant PID2022-139117NB-C44.
\end{acknowledgments}

\begin{contribution}

V.M., D.B., and C.C. cross-matched the sample with the catalogs. V.M. and I.A. prepared the observing proposals. A.F. and D.B. developed the pipeline for spectral processing and analysis. D.B., C.C., and A.Z. contributed to writing the manuscript. All authors contributed to the interpretation and discussion of the results.


\end{contribution}

%
\facilities{Calar Alto observatory: 2.2m CAHA telescope}

\software{astropy \citep{Robitaille2013,Price2018,Price2022}, ccdproc \citep{Craig2017}, SciPy \citep{Virtanen2020}
          }


\appendix

\section{Optical images of sample sources} \label{app:a}

\begin{figure*}[p]
\centering

\includegraphics[width=0.24\textwidth]{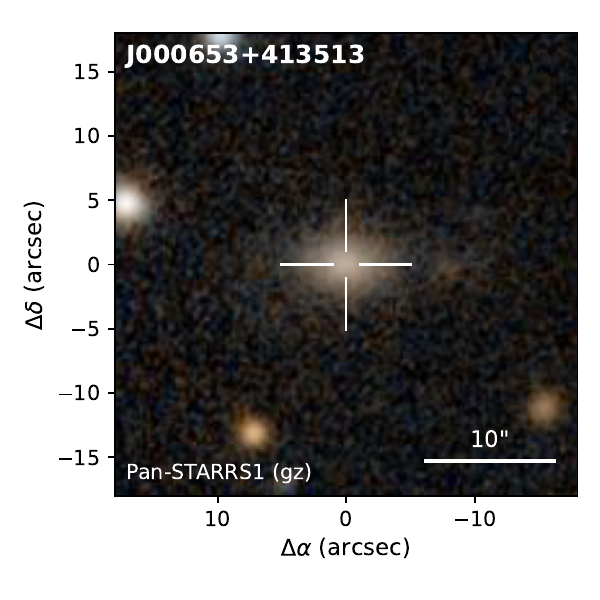}
\includegraphics[width=0.24\textwidth]{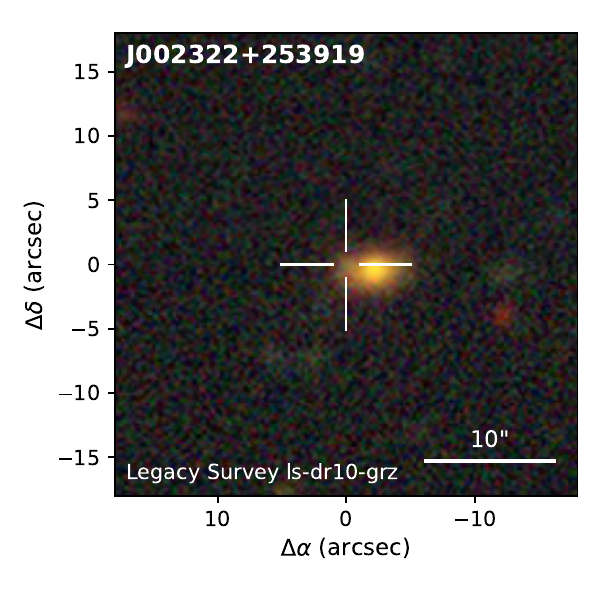}
\includegraphics[width=0.24\textwidth]{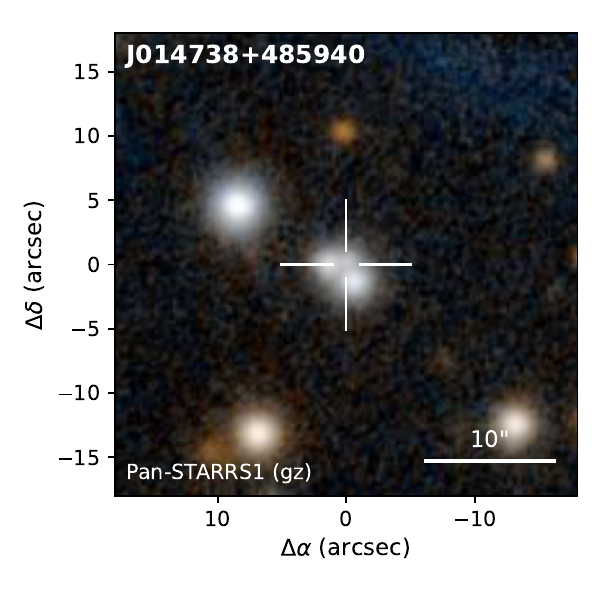}
\includegraphics[width=0.24\textwidth]{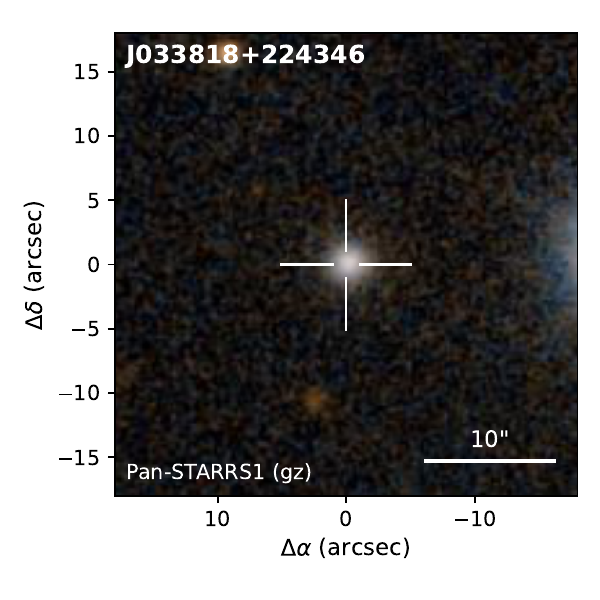}

\vspace{2mm}

\includegraphics[width=0.24\textwidth]{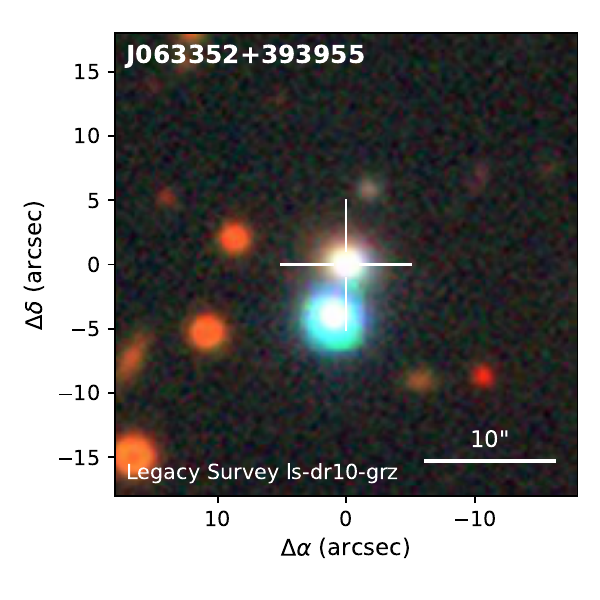}
\includegraphics[width=0.24\textwidth]{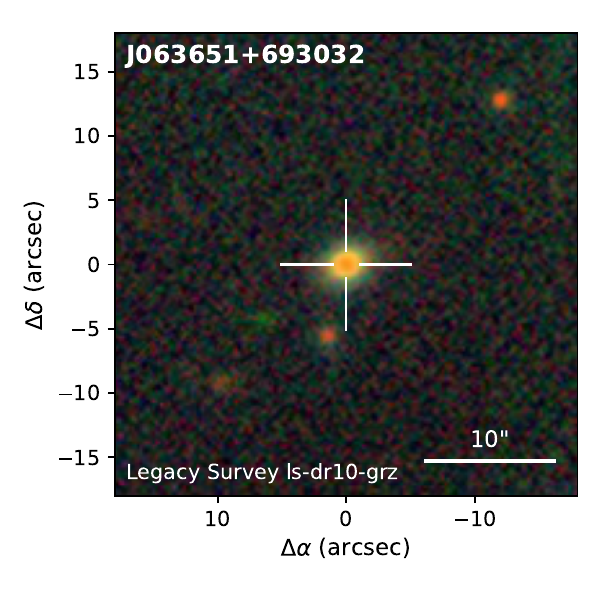}
\includegraphics[width=0.24\textwidth]{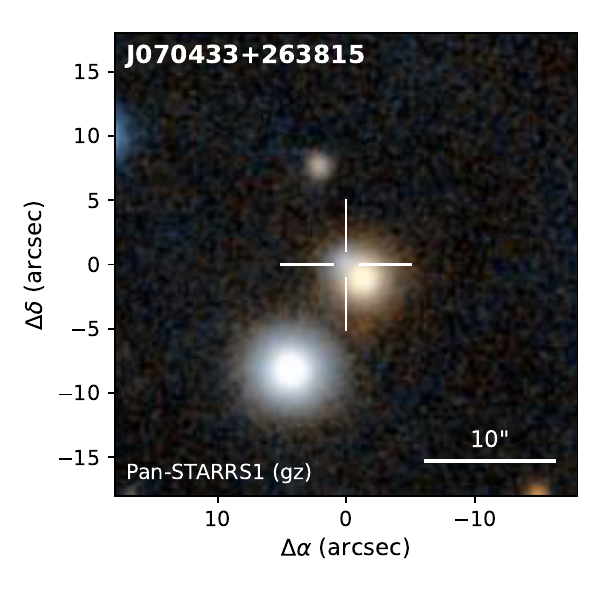}
\includegraphics[width=0.24\textwidth]{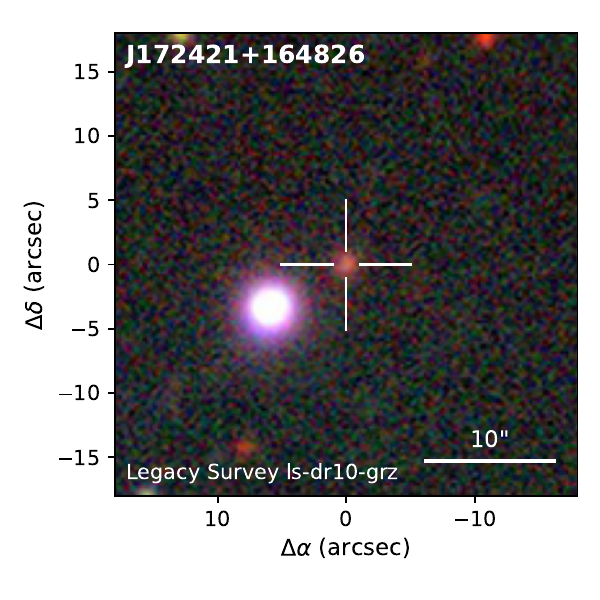}

\vspace{2mm}

\includegraphics[width=0.24\textwidth]{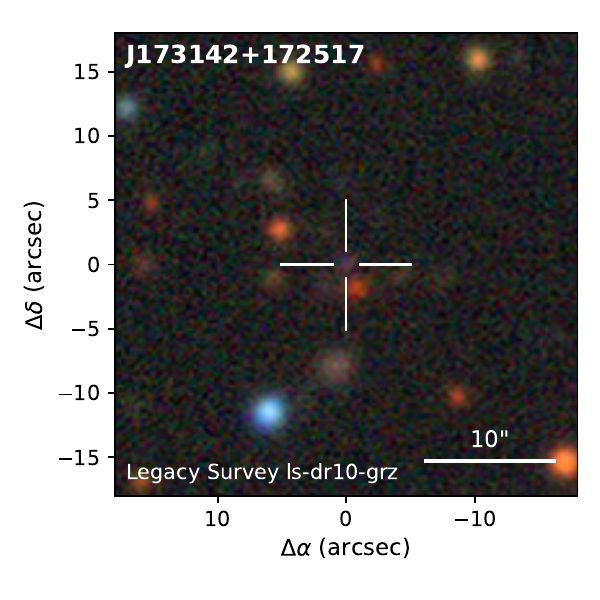}
\includegraphics[width=0.24\textwidth]{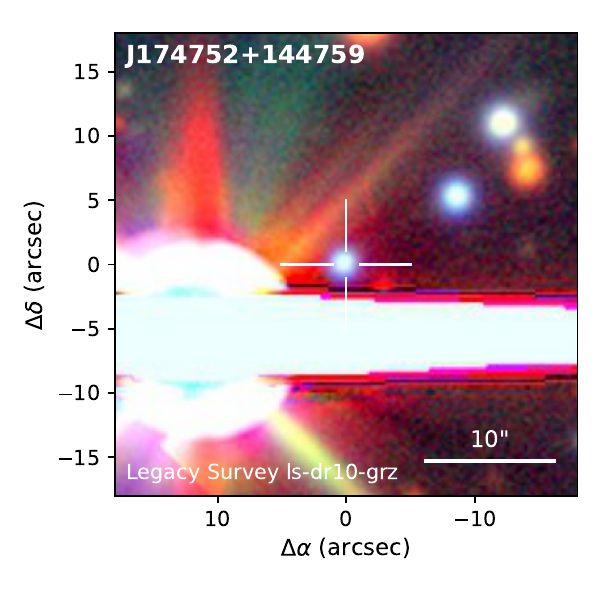}
\includegraphics[width=0.24\textwidth]{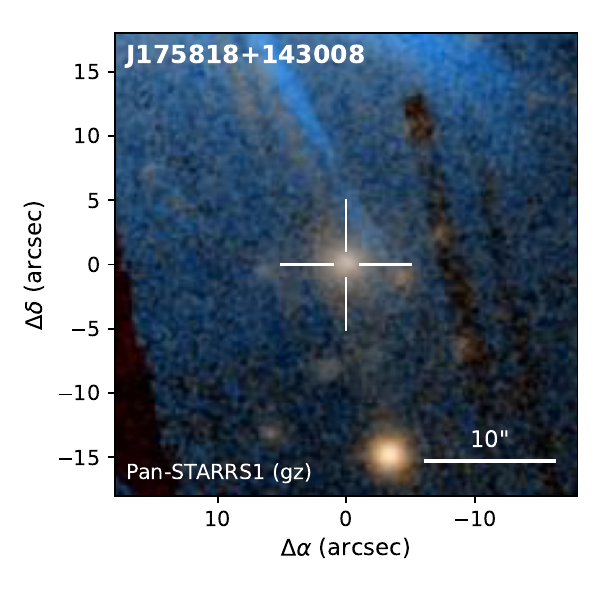}
\includegraphics[width=0.24\textwidth]{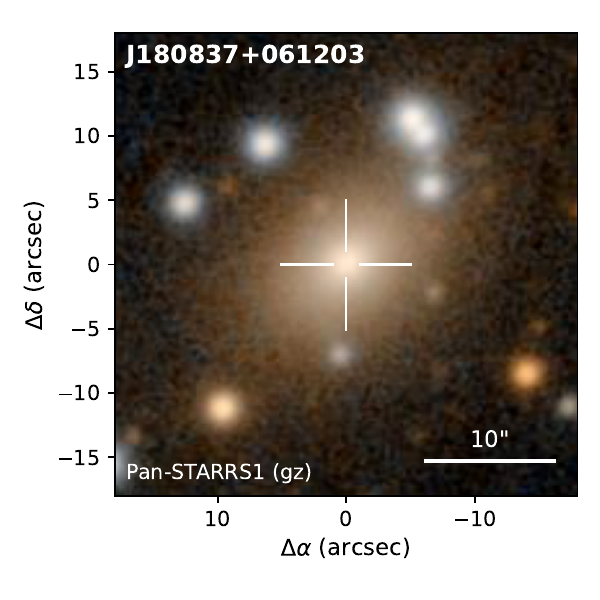}

\vspace{2mm}

\includegraphics[width=0.24\textwidth]{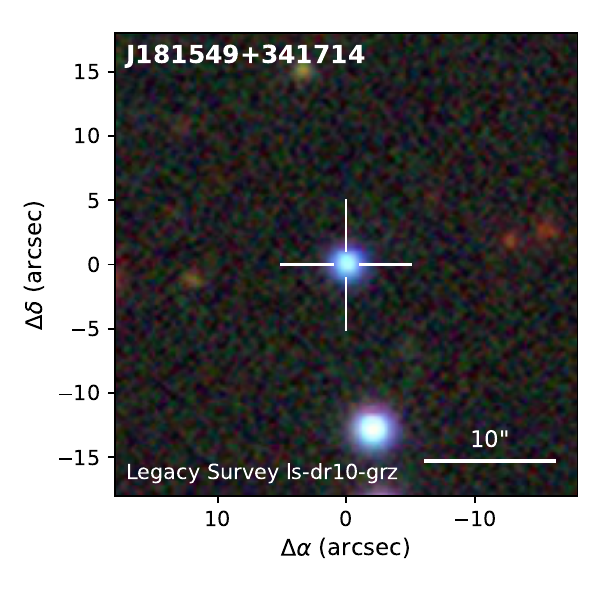}
\includegraphics[width=0.24\textwidth]{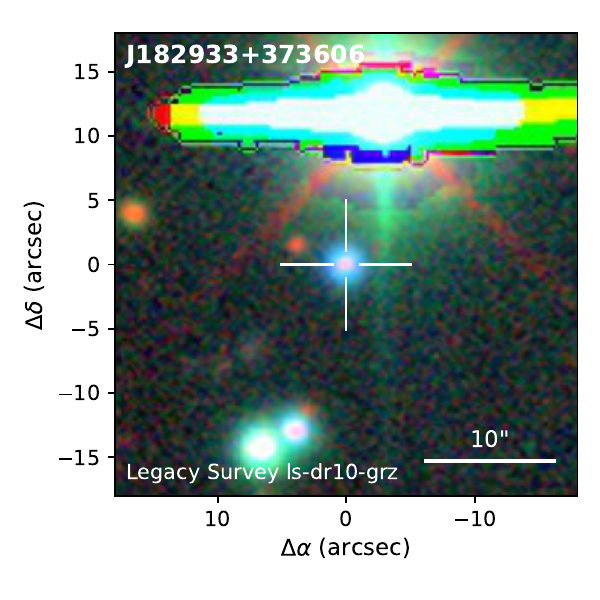}
\includegraphics[width=0.24\textwidth]{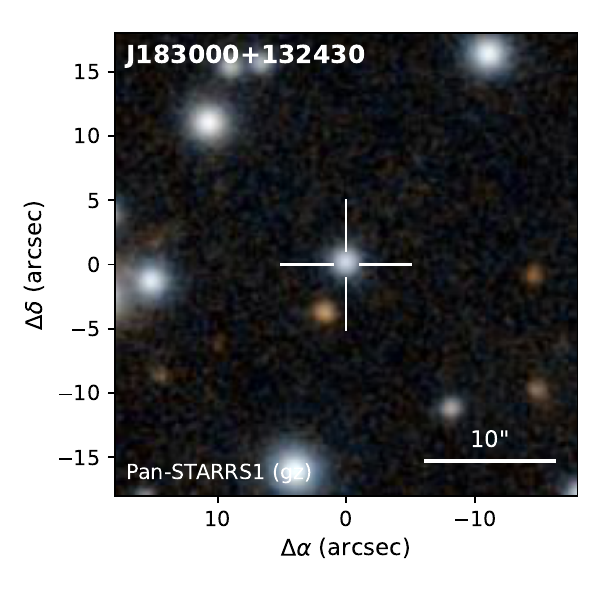}
\includegraphics[width=0.24\textwidth]{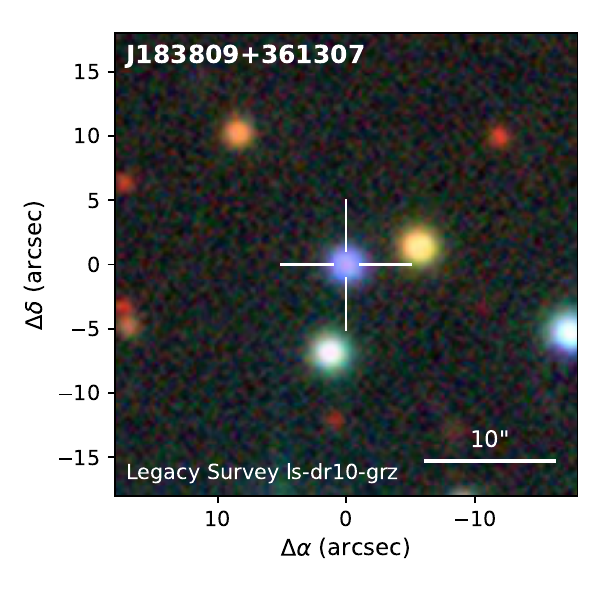}

\caption{Optical images of sample sources (continued in Figure~\ref{fig:grid2}). The crosshairs indicates the radio source positions. The same images with overlaid radio contours are available in the Harvard Dataverse (See Sec.~\ref{sec:data}).}
\label{fig:grid1}
\end{figure*}

\begin{figure*}[p]
\centering

\includegraphics[width=0.24\textwidth]{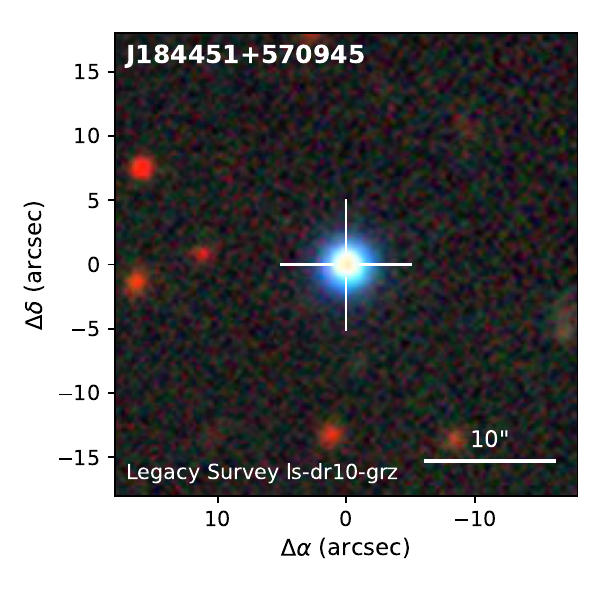}
\includegraphics[width=0.24\textwidth]{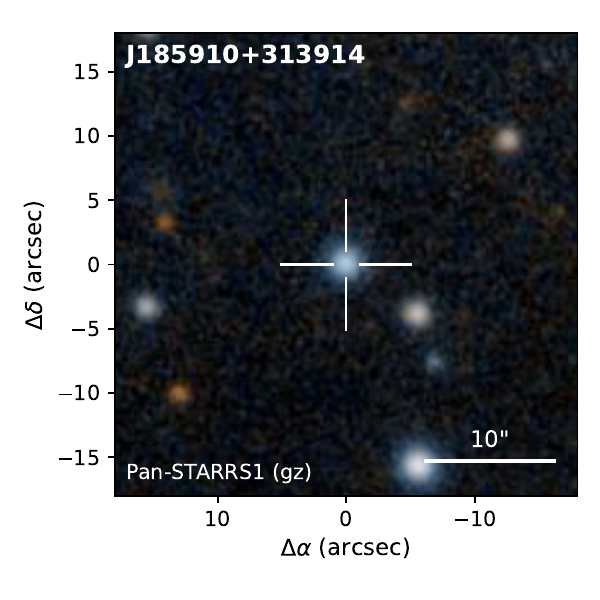}
\includegraphics[width=0.24\textwidth]{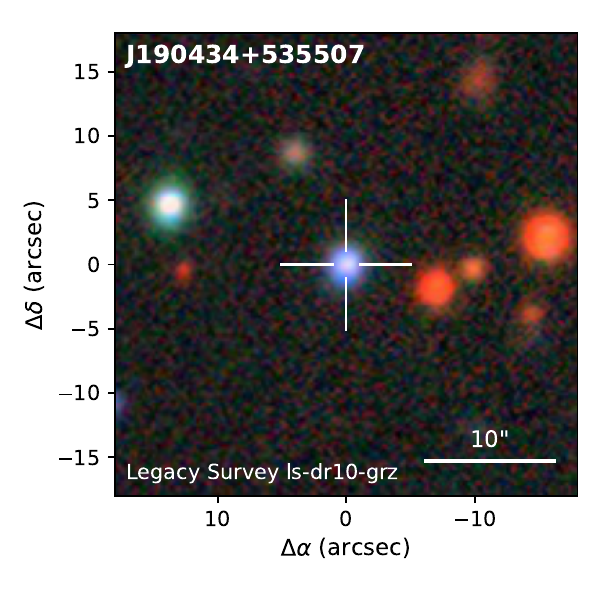}
\includegraphics[width=0.24\textwidth]{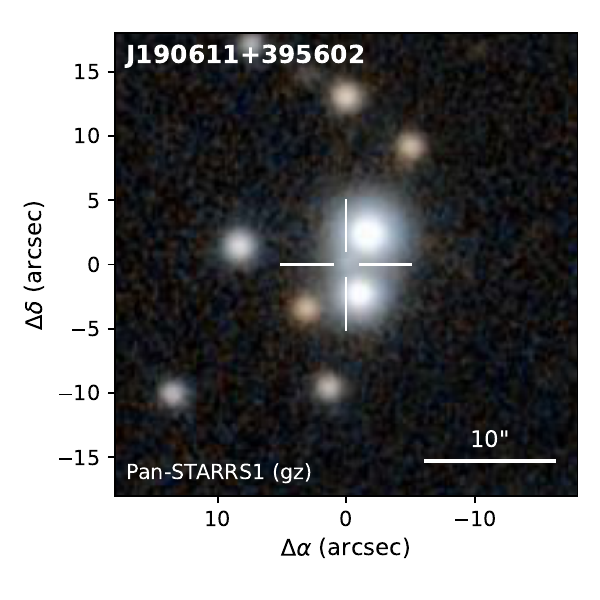}

\vspace{2mm}

\includegraphics[width=0.24\textwidth]{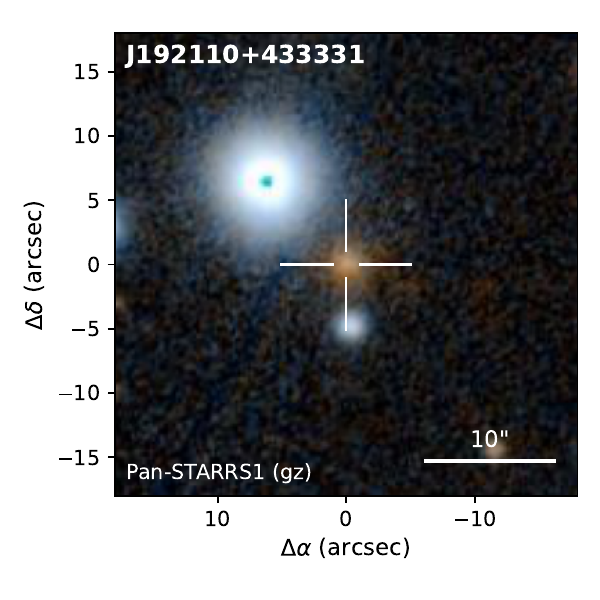}
\includegraphics[width=0.24\textwidth]{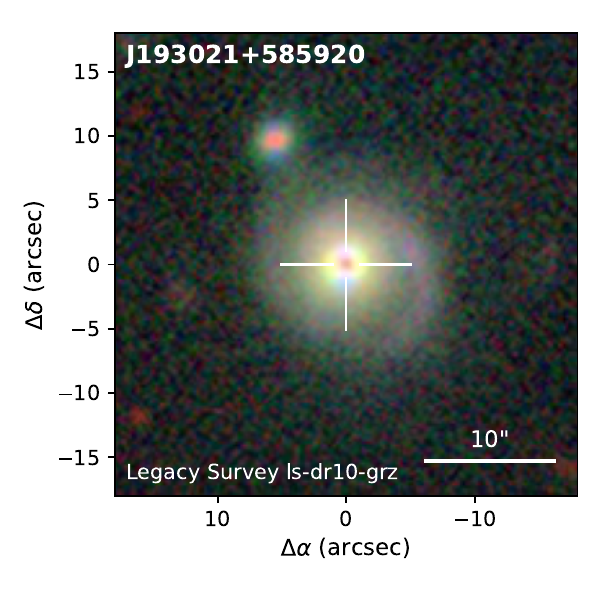}
\includegraphics[width=0.24\textwidth]{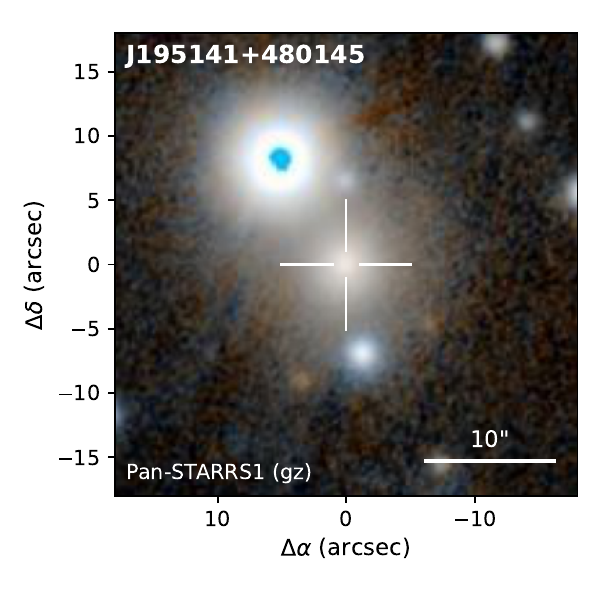}
\includegraphics[width=0.24\textwidth]{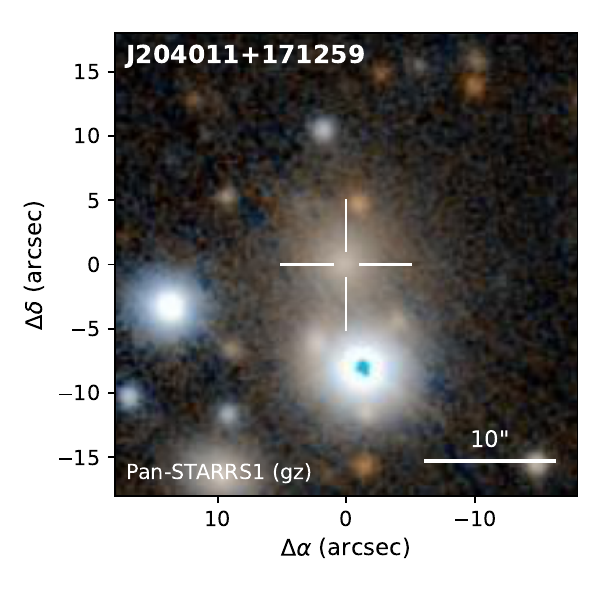}

\vspace{2mm}

\includegraphics[width=0.24\textwidth]{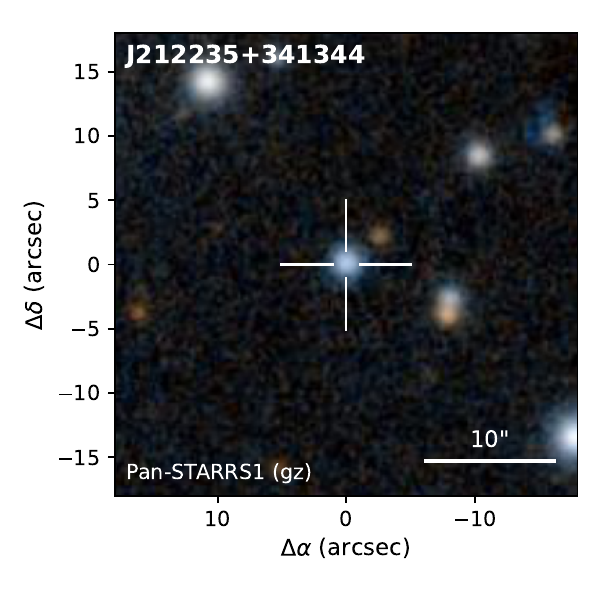}
\includegraphics[width=0.24\textwidth]{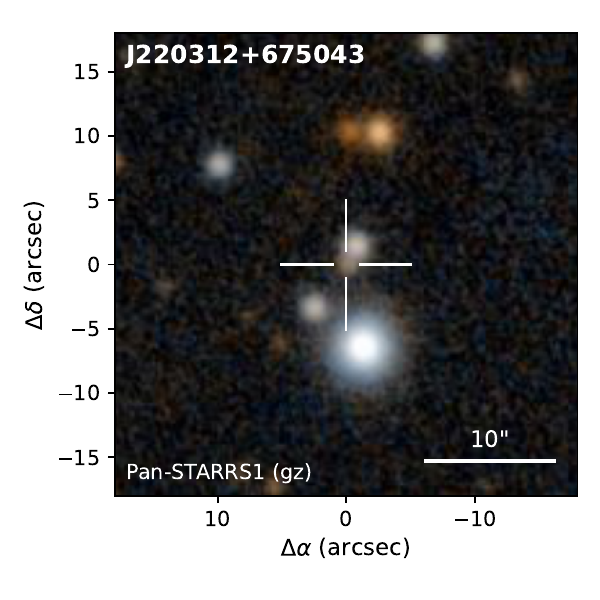}
\includegraphics[width=0.24\textwidth]{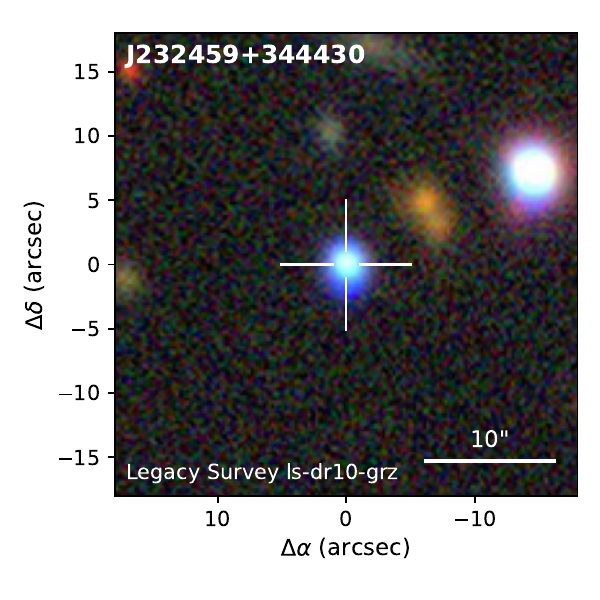}

\caption{Continued.}
\label{fig:grid2}
\end{figure*}


\bibliography{Cahaspectra}{}
\bibliographystyle{aasjournalv7}



\end{document}